\documentclass{aa}  
\usepackage{blindtext}
\usepackage{graphicx}
\usepackage{txfonts}
\usepackage{xcolor}
\usepackage{amssymb}
\usepackage{subcaption}         
\usepackage{lscape}             
\usepackage{placeins}           
\newcommand{\shell}{G266.18$-$1.15}
\newcommand{\herschel}{Herschel\,}
\newcommand{\wise}{WISE\,}
\newcommand{\um}{\,$\mu$m\,} 
\newcommand{\degree}{$^{\circ}$}
\newcommand{\pom}{$\pm$}

\begin{document}

   \title{A peculiar ORC candidate towards the Vela region}



   \author{F. Bufano\inst{1}, 
   C. Bordiu\inst{1,2}, 
   F. Cavallaro\inst{1},  
   A.M. Hopkins\inst{3}, 
   R.P. Norris\inst{4,5}, 
   S. Loru\inst{1}, 
   J. R. Rizzo\inst{6}, 
   M. D. Filipovi{\'c} \inst{5},\\
   J. Th. van Loon\inst{7},
   A. Bradley\inst{5},
   C. Buemi\inst{1}, 
    L. Heino\inst{1},  
   A. Ingallinera\inst{1},  
   P. Leto\inst{1}, 
   S.F. Rahman\inst{8},
  A.C. Ruggeri \inst{1},\\
   Z. Smeaton\inst{5},  
   S. Taziaux \inst{9},
   C. Trigilio\inst{1}, 
   G. Umana\inst{1} 
   \and T. Zafar\inst{3}}

   \institute{INAF, Osservatorio Astrofisico di Catania, Via Santa Sofia 78, 95123 Catania, IT\\
   \email{filomena.bufano@inaf.it}
   \and Instituto de Astrofísica de Andalucía (IAA-CSIC), Glorieta de la Astronomía s/n, E-18008 Granada, Spain 
   \and School of Mathematical and Physical Sciences, 12 Wally’s Walk, Macquarie University, NSW 2109, Australia
   \and Australia Telescope National Facility, CSIRO Space and Astronomy, PO Box 76, Epping, NSW 1710, Australia
   \and Western Sydney University, Locked Bag 1797, Penrith South DC, NSW 2751, Australia
   \and ISDEFE, C. Beatriz de Bobadilla 3, 28040 Madrid, Spain
   \and Lennard-Jones Laboratories, Keele University, ST5 5BG, UK
   \and {SBASSE at Lahore University of Management Sciences, LUMS,54792, Lahore, Pakistan}
   \and{Ruhr University Bochum, Faculty of Physics and Astronomy, Astronomical Institute (AIRUB), Universitätsstraße 150, 44801 Bochum, Germany}
   }

   \date{}

 
  \abstract
   {Recent large-area radio continuum surveys, such as the SARAO MeerKAT Galactic Plane Survey (SMGPS) and the Evolutionary Map of the Universe (EMU), have serendipitously uncovered numerous unclassified ring-like sources in the radio sky.}
   {We aim to investigate the physical nature and origin of G266.18-1.15, a radio source located in the complex Vela region, consisting of a bright central point source surrounded by a diffuse ring of radius approximately 43\arcsec.} 
   {We analysed MeerKAT observations at 1.3, 2.62, and 3.06 GHz and ASKAP/EMU data at 943 MHz, alongside multi-wavelength archival data. We measured the flux densities and spectral indices of both the central point object and the ring, and investigated the optical-to-infrared spectral energy distribution (SED) and the long-term mid-infrared variability of the central source.}
   {The central point source exhibits non-thermal radio emission with a spectral index of $\alpha = -0.39 \pm 0.12$. Detected at hard X-ray energies, it is obscured at optical wavelengths but shows strong infrared counterparts. NEOWISE data reveal significant, correlated mid-infrared variability. The extended radio ring structure is characterised by a flatter spectral index of $\alpha = -0.30 \pm 0.12$ and has no detectable infrared emission. }
   {We considered several Galactic scenarios, including association with Vela Jr, a Luminous Blue Variable star, a colliding-wind Wolf-Rayet binary, or a young supernova remnant. None fully explains the observed properties.  In an extragalactic framework, the radio morphology resembles that of Odd Radio Circles, where the WISE colours, variability, and SED of the central source are consistent with a heavily obscured active galactic nucleus, possibly hosted by a Dust-Obscured Galaxy with an additional star-forming+cold-dust component. However, the unusually flat spectral index of the ring and the unconfirmed nature of the central galaxy prevent a definitive classification. Consequently, we classify \shell\, as a strong ORC candidate, pending confirmation of the host galaxy.}


   \titlerunning{A peculiar ORC candidate towards the Vela region}
   \authorrunning{F. Bufano et al.}

   \maketitle
   \nolinenumbers

\section{Introduction}\label{intro}

The high sensitivity, angular resolution, and instantaneous field of view provided by Square Kilometre Array precursors are leading to an increasing number of serendipitous discoveries in the radio sky. Large-area continuum surveys like the Evolutionary Map of the Universe (EMU, \citealt{hop24, norris11}) and the SARAO MeerKAT Galactic Plane Survey (SMGPS, \citealt{goe24}) are currently capable of revealing previously undetected radio sources attributed to a wide range of astrophysical phenomena, ranging from new Galactic SNR candidates (e.g. \citealt{Anderson2025}) and pulsar wind nebulae \citep{laz24}, to complex extragalactic structures \citep{kor24,sme25,fil22}. 
Prominent among these findings are the Odd Radio Circles (ORCs, \citealt{nor21a, nor21b}), radio rings with no counterparts at other frequencies and an associated galaxy in the centre, whose discovery has sparked a search for similar morphologies, revealing numerous candidates and \lq\lq mimics\rq\rq \, \citep{bor24, kum24, fil25, Filipovic_ORC, taziaux25, degasperin2026}.\\
In this context, \citet{bor25b} presented a sample of 164 unclassified ring-like sources identified in the Galactic plane,  using data from the SMGPS extended source catalogue \citep{bor25a} and the Galactic Centre Mosaic \citep{hey22}. While tentative classifications were proposed for some objects in the sample, the nature of the majority remains elusive.
In this paper, we report on one of them, G266.18-1.15, whose classification has proven to be far from straightforward. Located toward the complex Vela region, this object presents a bright radio point source surrounded by a diffuse ring of emission, with observed properties that are not fully consistent with those of known sources.\\
We present new radio data from EMU and MeerKAT S-band observations, which are compared with multiwavelength public data to support the physical interpretation of the source.
In Section \ref{sec:data}, we present the datasets used to constrain the nature of \shell\, and the data reduction performed for the new radio observations; in Section $\ref{sec:shell_components}$, we describe and measure the physical parameters of the two components forming \shell; and finally in Section \ref{sec:discussion} we present several possible scenarios, with their respective strengths and weaknesses discussed and give the conclusions in Section \ref{sec:conclusions}.


\begin{figure*}[h!]
    \centering
    \includegraphics[width=1\linewidth]{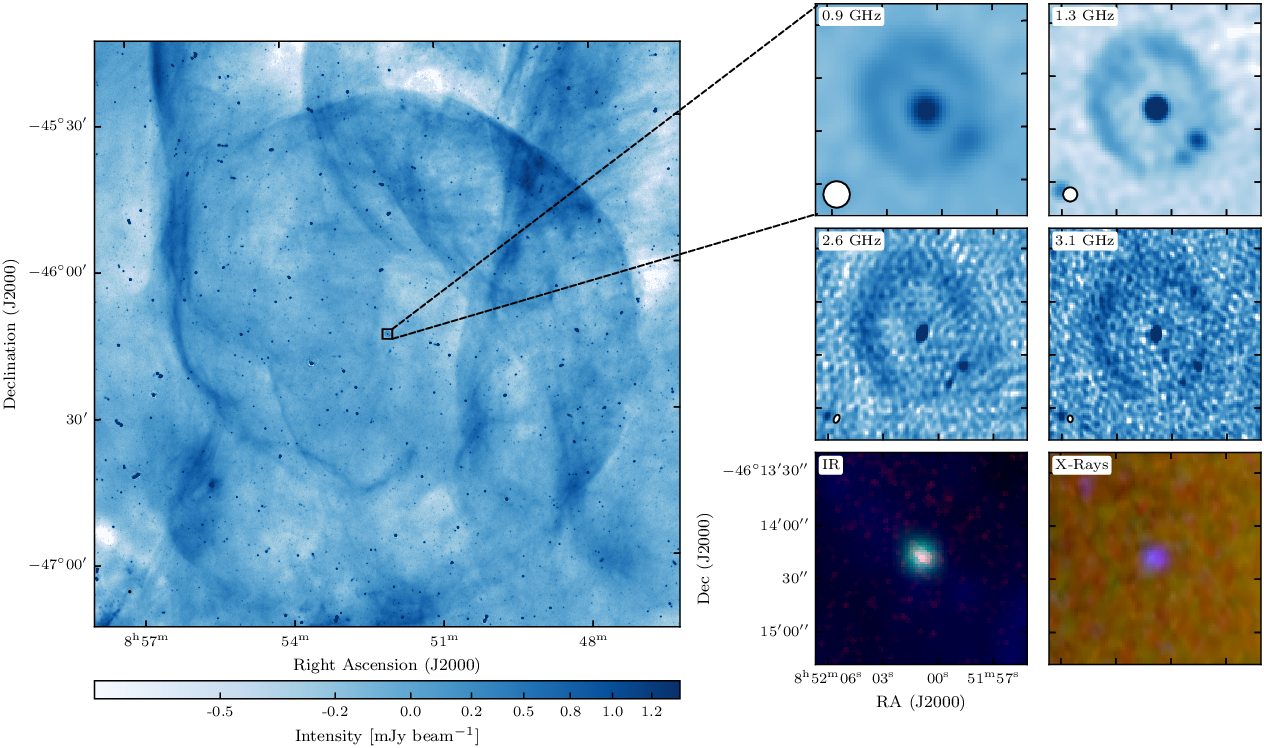}
    \caption{Left: the Vela Jr. region as observed by ASKAP/EMU. The square indicates the position of G266.18-1.15. Right: zoomed-in views of G266.18-1.15, showing radio continuum emission from EMU ($\nu_0$=0.9 GHz) and MeerKAT L-band (1.3 GHz), S2-band (2.6 GHz) and S4-bands (3.1 GHz). Also shown are RGB composites in infrared (R=70 \um, G=22 \um, B=12 \um) and X-ray (R=0.3--0.7 keV, G=0.7--1.2 keV, B=1.2--7.0 keV).}
    \label{fig:main}
\end{figure*}


\section{Observations and data reduction} \label{sec:data}
In order to infer the nature of \shell, we used data obtained at different frequencies, spanning from radio to X-ray frequencies.
Below we present the data collected, including data obtained with targeted observations and those from publicly available surveys or archival data.

\subsection{Radio data}
The extended radio source \shell\, was first detected in the SMGPS \citep{goe24}, which surveyed nearly half of the Galactic Plane ($l=2\degr-60\degr, 252\degr-358\degr$, $b=\pm1.5\degr$) in the L band (886--1678 MHz). Observations took place between July 21, 2018 and March 14, 2020, using 60 MeerKAT antennas. \\
In this work, we use the DR1 fitted broadband flux density map at the effective frequency $\nu_0$=1.3 GHz, with a synthesised beam of 8\arcsec$\times$8\arcsec and a rms of $\sim$20 $\mu$Jy beam$^{-1}$. SMGPS observations and data reduction procedures are detailed in \cite{goe24}.

Following the initial identification of the source \citep{bor25a}, \shell\, was observed again with MeerKAT in S band, using the S2 ($\nu_0$ = 2625 MHz) and S4 ($\nu_0$ = 3062.5 MHz) sub-bands. The observations were carried out on December 20, 2023 and January 14, 2024, as part of the project SCI-20230907-CB-01 (P.I.: C. Bordiu). The total on-source integration time was 20 minutes per band. The raw visibilities were reduced and imaged using the CARACAL pipeline \citep{joz20}. In particular, initial flagging of radio frequency interference (RFI) on the calibrator fields was performed using AOFlagger \citep{offringa2023}, together with automatic flagging of autocorrelations, shadowed antennas, and quack flags. Additional frequency ranges strongly affected by RFI were manually flagged giving a final effective bandwidth of 650 MHz in S2 and 600 MHz in S4.
Standard cross-calibration was then performed using the primary calibrator J0408$-$6545 to determine the bandpass and flux scale, while J0825$-$5010 was used to derive time-dependent complex gain solutions. The derived calibration tables were applied to the target field, after which the data were split and channel-averaged by a factor of four.
Further RFI mitigation on the target data was carried out using the Tricolour flagger \citep{hugo2022}. Imaging and self-calibration were subsequently performed using the CARACAL self-calibration workflow, employing two iterations of gain calibration solved with QuartiCal \citep{kenyon2025}. The imaging was carried out using multi-frequency synthesis with multi-scale CLEAN. The final images were produced with a pixel scale of 0.9\arcsec for S2 (beam size 4.8\arcsec$\times$ 2.9\arcsec) and 0.7\arcsec for S4 (beam size 3.8\arcsec$\times$ 2.8\arcsec), with an image size of 10240 pixels and using Briggs weighting, with a robust parameter of 0. The achieved rms is $\sim10 \,\mu$Jy in both bands.

Recently, the Vela region was observed  as part of the large-scale EMU survey, using 36 ASKAP antennas, at a central frequency of 943 MHz. Specifically, \shell\, is included in tile EMU\_0844-46, associated with ASKAP scheduling block SB74878, observed on July 19, 2025. The dataset was processed using the ASKAPsoft pipeline, which performs multi-frequency synthesis imaging, multi-scale CLEAN, and self-calibration \citep{askapsoft}. The final 943 MHz EMU image reaches a sensitivity of $\sim$30 $\mu$Jy beam$^{-1}$, and has a synthesised beam of $15\arcsec \times 15\arcsec$.

\subsection{Ancillary data}
In order to get a broader view about \shell\, and its physical nature, we searched public databases covering different wavelength ranges. \\
We collected information from:
\begin{itemize}
 
    \item The Hi-GAL survey \citep{HIGAL}, performed using the Photoconductor Array Camera and Spectrometer (PACS; \citealt{PACS}) and the Spectral and Photometric Imaging Receiver (SPIRE; \citealt{SPIRE}) instruments on-board the \herschel Space Observatory. Hi-GAL maps the Galactic plane (0\degree $\le l \le$ 360\degree, $\mid b\mid \le$ 1\degree) in five wavebands, namely  70\um, 160\um, 250\um, 350\um\,  and 500\um, providing a well-sampled coverage of the frequency range at angular resolutions equal to 6\arcsec.7, 11\arcsec, 18\arcsec, 25\arcsec and 37\arcsec, respectively. PACS Point Source Catalogs 2 \citep{HerschelCatalog} were also consulted. \\
   
    \item AllWISE survey of the Wide-field Infrared Survey Explorer mission (\wise), an all-sky mission in four IR bands, namely 3.4\um , 4.6 \um , 12\um,  and 22\um, with angular resolution of  6\arcsec.1, 6\arcsec.4, 6\arcsec.5, and 12\arcsec, respectively \citep{wise}.
    We used estimated flux densities catalogued in the Source Catalogue \citep{wise_catalogue} and archival maps from the WISE All-Sky Data Release\footnote{https://irsa.ipac.caltech.edu/Missions/wise.html}. We also queried the NEOWISE Reactivation Database \citep{NEOWISE} and  retrieved the photometric measurements collected over an extended time baseline. \\

   \item The SPICY catalogue \citet{Kuhn2021}, based on Spitzer/IRAC observations, in which the central source of \shell\, is identified as SPICY 1698.\\
      
    \item The 2MASS All-Sky Catalog of Point Sources \cite{2MASS_catalogue} from the  Two Micron All Sky Survey (2MASS) project, which uniformly scanned the entire sky simultaneously in the NIR J (1.25 \um), H (1.65 \um), and Ks (2.17 \um) bands.\\

    \item the DECam Plane Survey (DECaPS2; \citealt{Saydjari2023}), which provides deep $grizY$ imaging of the southern Galactic plane obtained with DECam on the 4-m Blanco telescope. We retrieved the coadded FITS cutouts in the five bands from the Legacy Survey viewer, with a pixel scale $0.262\arcsec\,\mathrm{pixel}^{-1}$. The cutouts were treated as flux-calibrated images in nanomaggies per pixel\footnote{A flux of 1 nMgy corresponds to an AB magnitude of $m_{\rm AB}=22.5$ mag, equivalent to 3.631 $\mu$Jy.}. We also referred to the DECaPS2 source catalogue. \\

    \item The 4XMM-DR14 catalogue \citep{XMM_cat}: the source was observed in 5 different epochs starting from 2003 in the 5 different EPIC X-ray energy bands (EP2, EP3, EP4, EP5 and EP8) covering an energy interval from 0.2 keV to 12 keV\footnote{ https://nxsa.esac.esa.int/nxsa-web/\#search}.    
\end{itemize}

\section{G266.18-1.15: morphology, flux density and spectral index } \label{sec:shell_components}

 \shell\, consists of a  radio ring emission surrounding a point radio source in the centre. The radio ring is centred at RA=08$^{\text{h}}$:52$^{\text{m}}$:00$^{\text{s}}$.83 and Dec=-46$^{\circ}$:14\arcmin:18\arcsec.2 (J2000.0), with an approximate radius of 43\arcsec.
As shown in Fig.~\ref{fig:main}, the source appears embedded within the extended structure of the Vela Jr SNR, as clearly visible in the ASKAP/EMU tile cutout (left panel). Close-up views of the source at different wavelengths, including X-ray, infrared and radio are shown in Fig.\ref{fig:main} (right panel).

\subsection{The central source}\label{sec:central_source}
The central component of \shell\, is a point source in all four radio bands, whose  flux densities are listed in Table \ref{table:radio_flux_central}. Flux densities were estimated from the peak brightness in each band, and the associated uncertainties were calculated by adding in quadrature the statistical uncertainty and the calibration one, conservatively assumed to be 10\% of the measured flux density for all the maps.\\

As a first step, we investigated whether the apparent association between the central compact source and the surrounding ring of \shell\, could be due to a chance alignment. To this end, we estimated the local surface density of compact radio sources using the SMGPS catalogue \citep{Mutale}, considering a circular annulus extending from 2\arcmin\ to 10\arcmin\ around the central source. We obtained a surface density of $\Sigma = 0.567$ sources arcmin$^{-2}$ when including all catalogue sources detected above $5\sigma$, decreasing to $\Sigma = 0.013$ sources arcmin$^{-2}$ when restricting the sample to sources brighter than the central component. 
Assuming a Poisson spatial distribution, the probability of finding an unrelated radio source within 1.7\arcsec (found by adding in quadrature the uncertainties associated with the ring-centre determination and the astrometric precision) is approximately 0.14\% when considering all catalogue sources, decreasing to 0.0033\% when considering only sources brighter than the central component. Although a chance superposition cannot be entirely ruled out, these results strongly favour a physical association between the central source and the surrounding ring.

\begin{figure}[h!]
   \centering
   \includegraphics[width=\hsize]{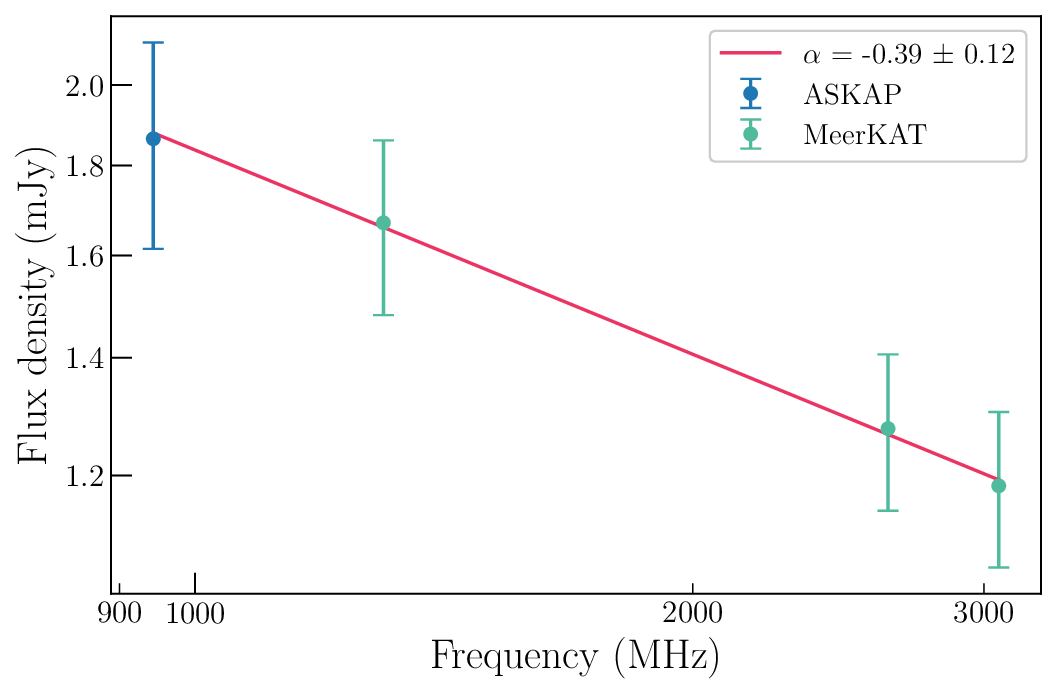}\\
      \includegraphics[width=\hsize]{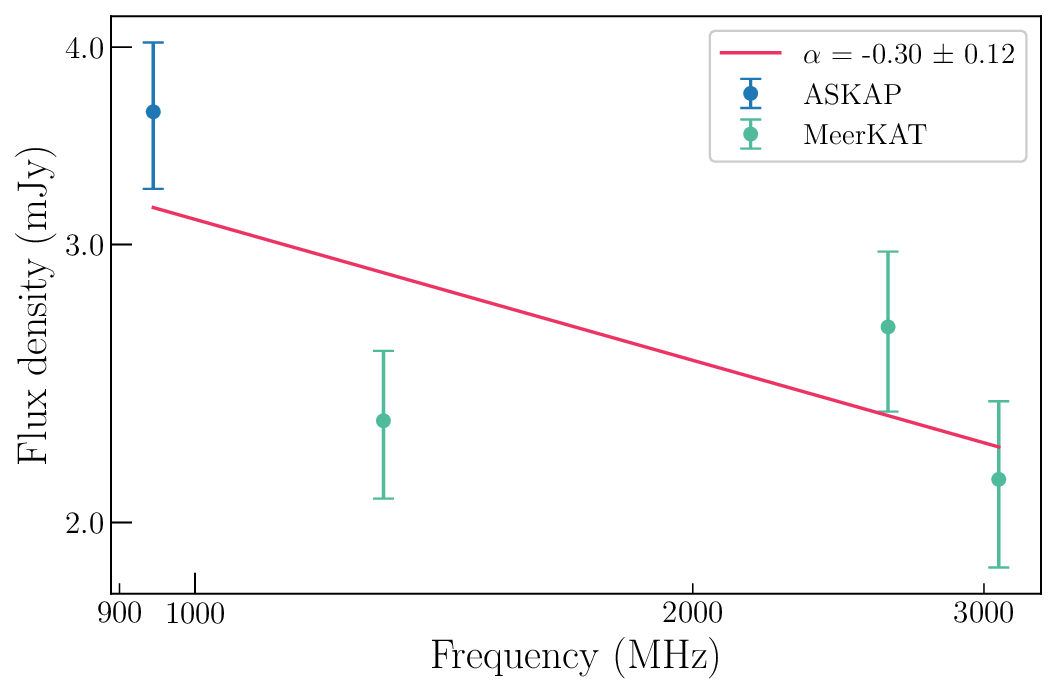}
      \caption{Radio spectral energy distribution of the central source ({\it upper panel}) and of the extended shell ({\it lower panel}). The red line indicates the power law fit to the data used to obtain the spectral index. Both axes are shown on a logarithmic scale.}
         \label{fig:spix}
   \end{figure}

 Radio flux densities from Table \ref{table:radio_flux_central} were used to estimate the central component spectral index by fitting a power law using the {\it curve\_fit} function of the Scipy package. The resulting value, $\alpha= -0.39 \pm 0.12 $, where $\mathrm{F_{\nu}} \propto \nu^{\alpha}$ (Fig.\ref{fig:spix}, upper panel), reveals a non-thermal emission.\\
From a search in SIMBAD, we found a coincident 2MASS source, named 2MASS J08520086-4614178 \citep{2MASS_catalogue},
 with NIR magnitudes H=15.73\pom 0.16 mag and K= 14.97\pom 0.18 mag (no detection in J-band, with a 17 mag upper-limit).
\citet{Kuhn2021} catalogued the central object as SPICY 1698 ([3.6]=13.07\pom0.06 mag; [4.5]=12.06\pom0.07 mag, [5.8]= 11.05\pom0.07 mag, [8.0]=9.68\pom0.04 mag; see Tab. \ref{tab:ir_photometry}) and classified it as a Young Stellar Object (YSO) candidate, based solely on its IR colours. However, there is no further evidence of ongoing star formation activity in the surrounding region: the closest YSO lies at a distance of $\sim3.5\arcmin$ from our source, and only two additional YSOs are found within $10\arcmin$ \citep{Kuhn2021}.\\ 

\begin{figure*}[h!]
   \centering
   \includegraphics[width=\hsize]{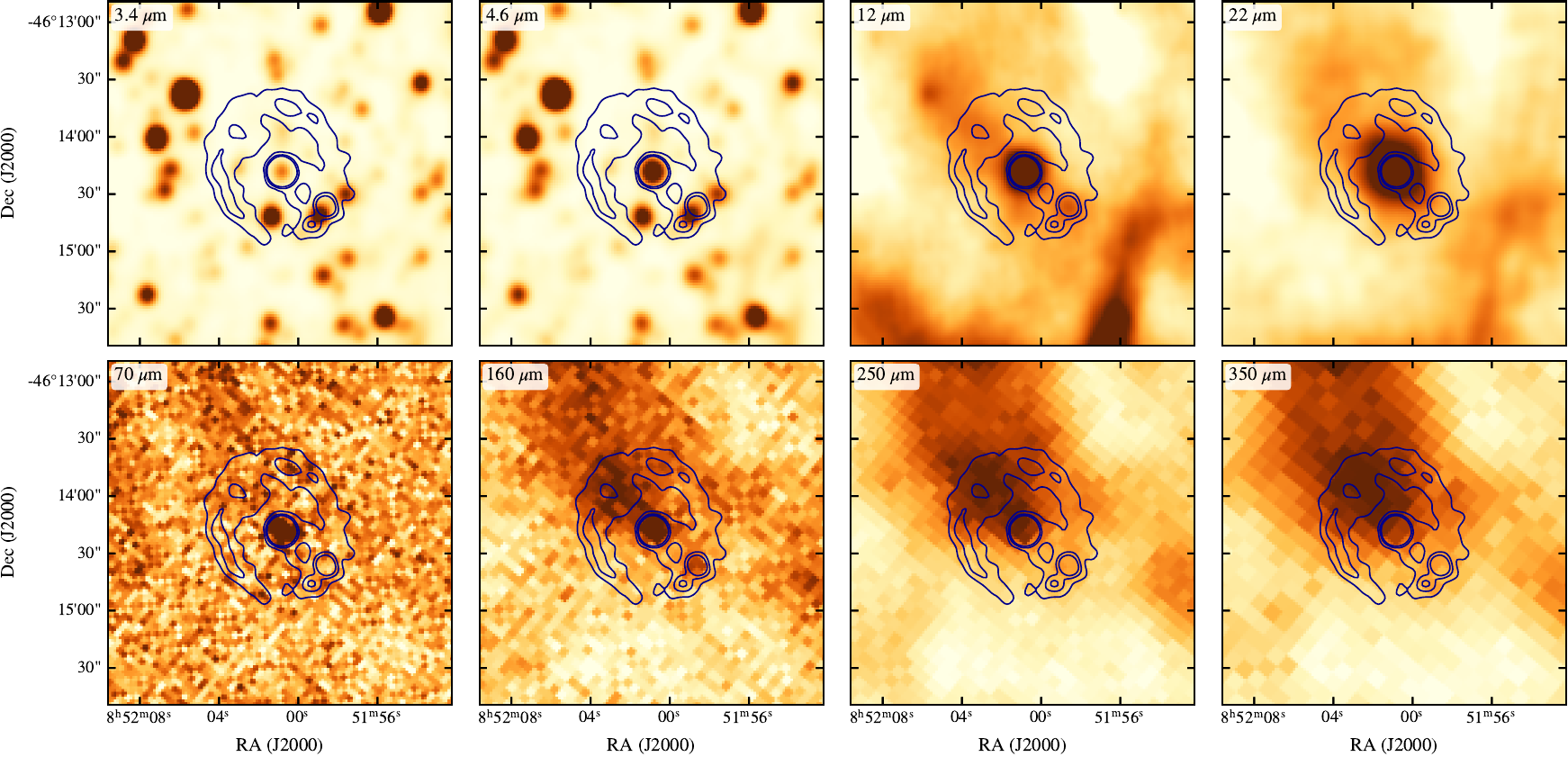}
      \caption{IR view of \shell\, at different wavelengths: upper panel, from left to right, \wise\, maps at 3.4, 4.6, 12 and 22 \um; lower panel, from left to right, \herschel\, maps from Hi-GAL survey at 70, 160, 250 and 350\um. Superimposed in blue, radio contours from 1.3 GHz map (MK-Lband) at 0.05, 0.1, 0.15 mJy/beam}
         \label{fig:IR}
   \end{figure*}

We also found a coincident source from \wise compact objects catalogue with IR magnitudes W1=13.38\pom 0.03 mag; W2=11.92\pom 0.03 mag; W3=8.68\pom 0.03 mag; W4=5.58\pom0.03 mag \citep{wise_catalogue}. Thus the central object results to be a highly reddened source. \\
In Fig.\ref{fig:IR}, \wise maps are shown: W1 and W2 bands reveal a high density of point-like sources in the field, with a clear emission from the central component of \shell, which turns more intense at W3 and W4 bands, as expected from the measured fluxes in the catalogue.
In FIR Hi-GAL survey images (lower panels in Fig.\ref{fig:IR}), we have a clear detection of the central source at 70 \um. At wavelengths longer than 160 \um, a strong diffuse emission is present in the north-eastern edge of \shell, plausibly a chance alignment due to line-of-sight projection and/or the complex environment. Such contamination from the environment together with a lower spatial resolution precludes the identification of the central object of \shell\, at $\lambda > 160$\um. The central source fluxes at 70\um and 160\um are reported in the PACS Point Source Catalogs 2, among the high-reliability sources (\citealt{HerschelCatalog}, see Table \ref{tab:ir_photometry}).\\

\begin{figure}
    \centering 
    \includegraphics[width=\linewidth]{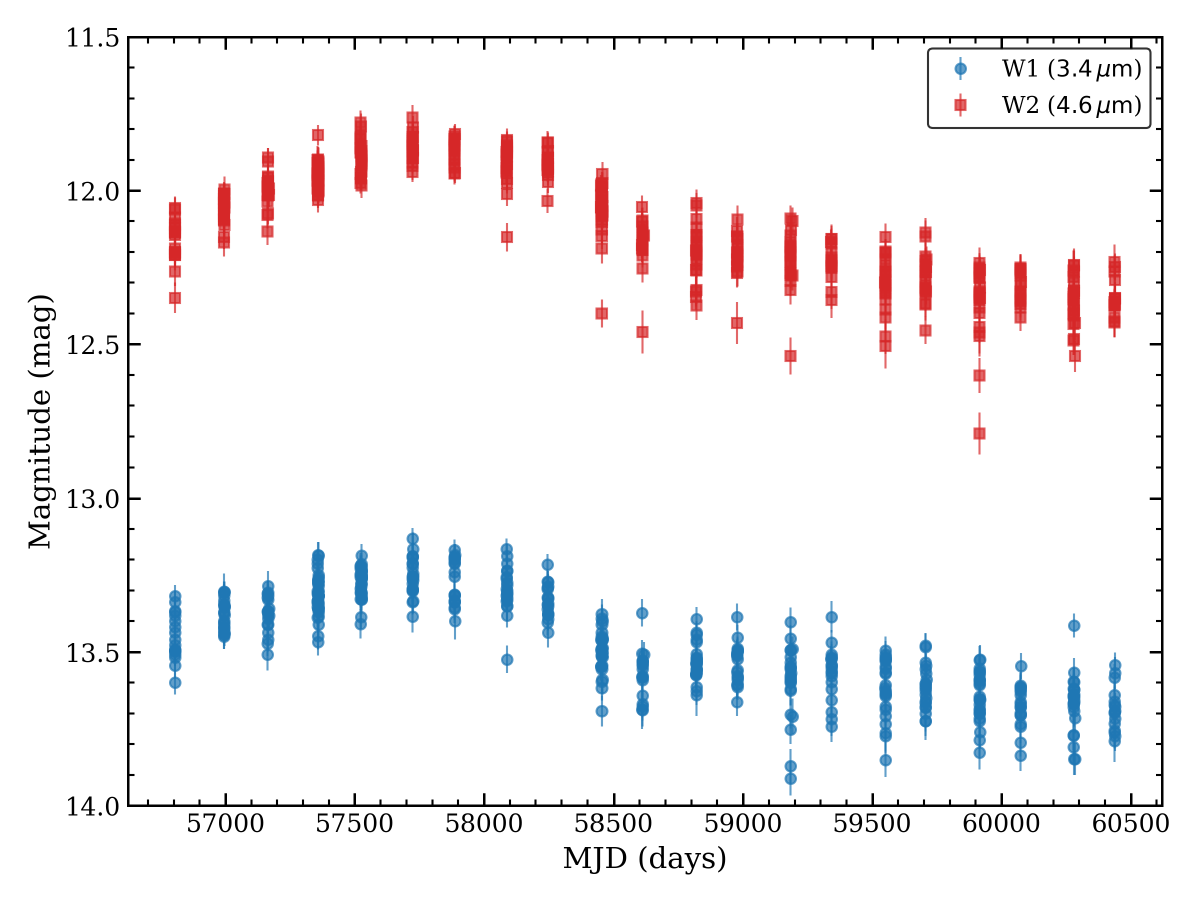}\\
    \includegraphics[angle=0,width=1\linewidth]{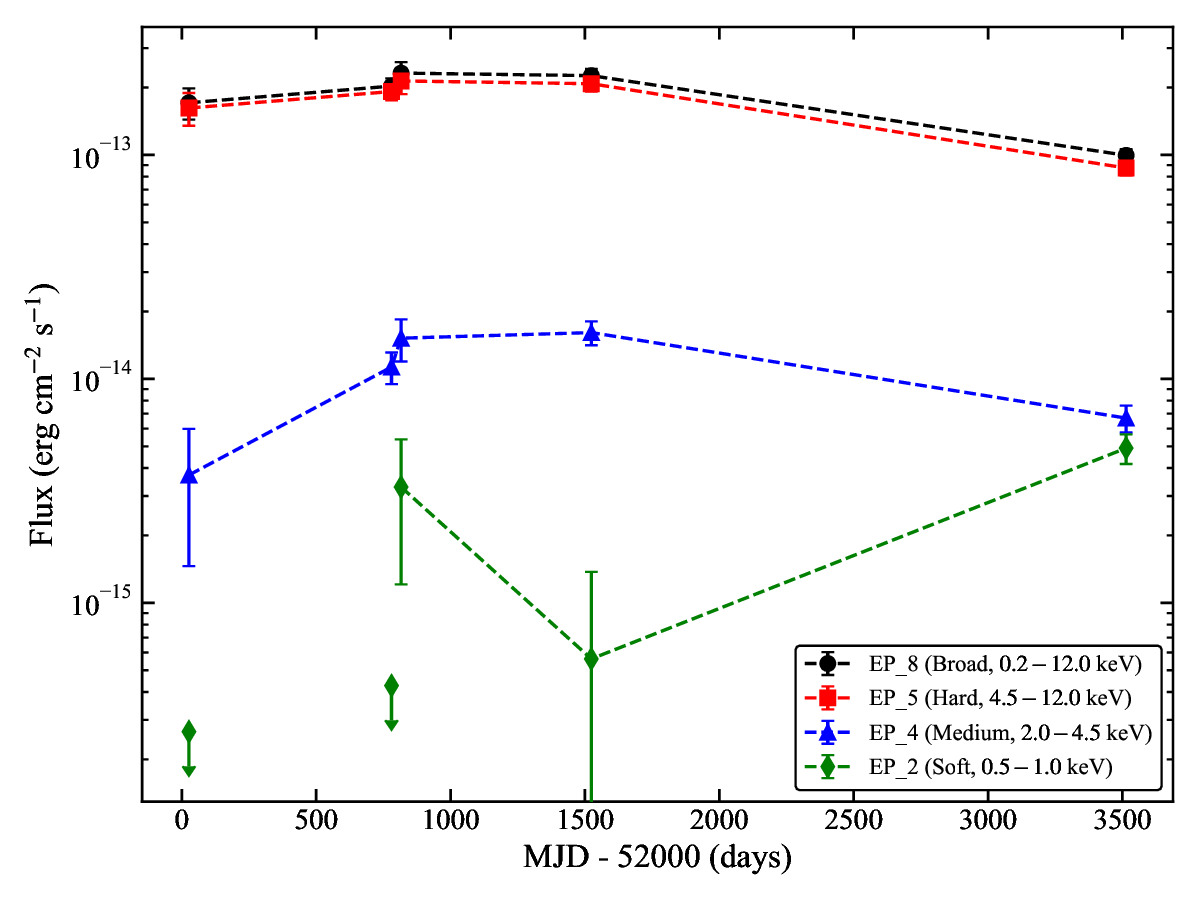}
    
    \caption{{\it Upper Panel}: NEOWISE W1 and W2 light curves of the central object of \shell, highlighting the multi-year, high-amplitude mid-infrared variability. {\it Lower Panel}: Long-term XMM-Newton X-ray light curves of the central source. The fluxes are shown in four different energy bands: broad ($0.2-12.0$ keV, black circles), hard ($4.5-12.0$ keV, red squares), medium ($2.0-4.5$ keV, blue triangles), and soft ($0.5-1.0$ keV, green diamonds). Non-detections in the softer bands are plotted as $1\sigma$ upper limits, indicated by downward arrows.}
    \label{fig:neowise}
\end{figure}

The NEOWISE light curve of the central object (Fig.\ref{fig:neowise}, upper panel) reveals a strong, long-term, and correlated variability in both W1 and W2 bands, with an amplitude of $\sim 0.5$ mag over a baseline of several years. The estimated fractional variability amplitude is  $F_{var} = 15.0\% \pm 0.2\%$ for the W1 band and $16.6\% \pm 0.2\%$ for the W2 band \citep{Vaughan}, confirming a highly significant intrinsic variability.\\

\begin{figure}[h!]
   \centering
   \includegraphics[width=\hsize]
   {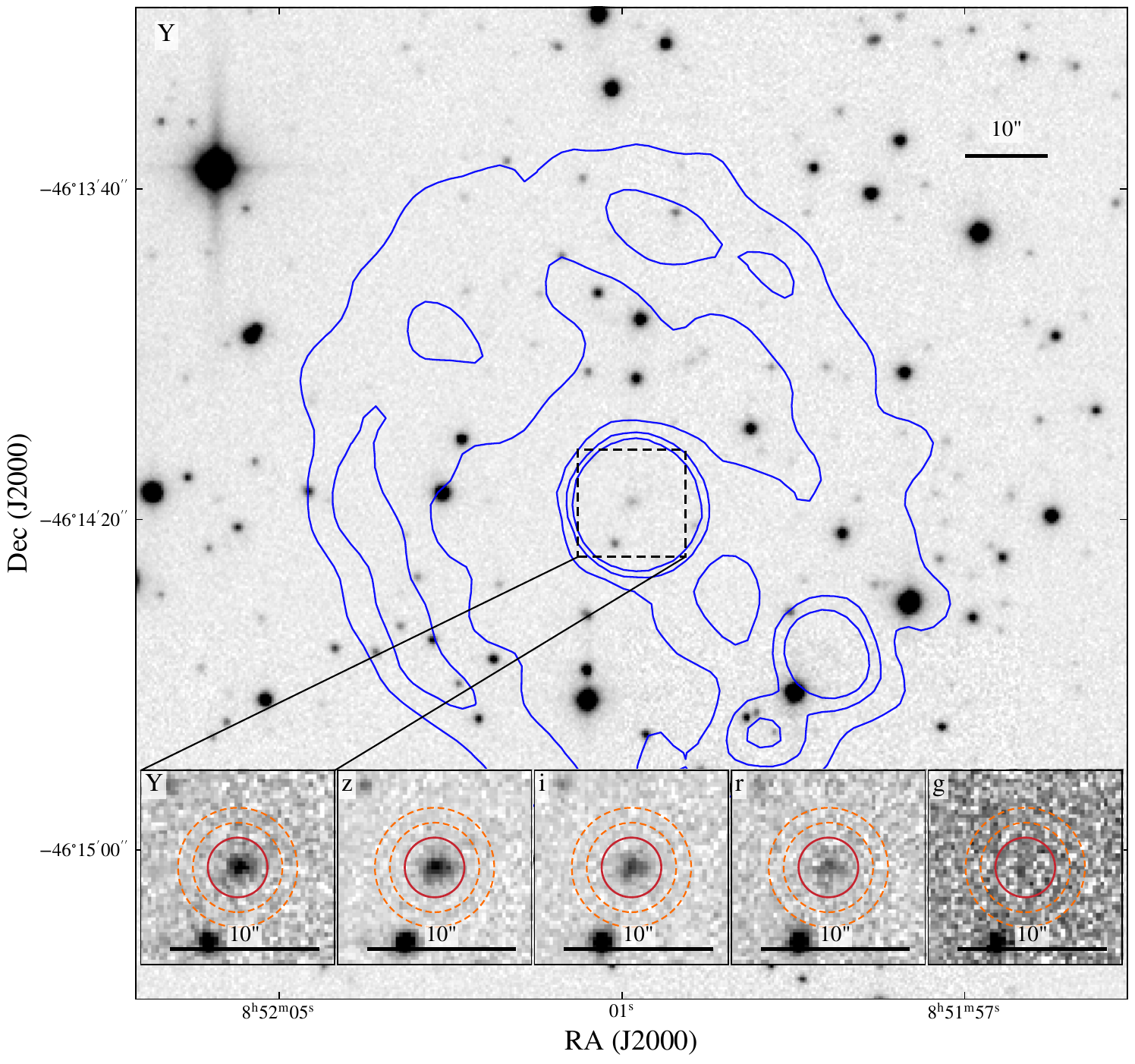}
      \caption{
      DECaPS2 $Y$-band image of \shell\, field, with its MeerKAT L-band radio contours overlaid in blue at 0.05, 0.10, and 0.15 mJy beam$^{-1}$. The black dashed square marks the region enlarged in the five lower panels, which show the DECaPS2 images in the $Y$, $z$, $i$, $r$, and $g$ bands, from left to right. In each lower panel, the red solid circle marks the $2\arcsec$ radius used for aperture photometry, while the orange dashed circles delineate the $3\arcsec$--$4\arcsec$ annulus adopted for estimating the local background. }
    \label{fig:decaps2_ap}
    \end{figure}

At optical wavelengths, the DECaPS2 source catalogue contains three entries within $0.8\arcsec$ of the central component.  
These entries may represent distinct blended sources or the decomposition of a
marginally resolved counterpart into multiple components by the catalogue
photometry pipeline. To measure the emission in a consistent region without
assuming a single point-like component, we therefore performed circular-aperture
photometry (Fig.~\ref{fig:decaps2_ap}).
We adopted an aperture radius of $2\arcsec$ and estimated the local median background ($3\sigma$-clip) measured in a concentric annulus with inner and outer radii of $3\arcsec$ and $4\arcsec$, respectively. 
The DECaPS2 fluxes were converted to the \citet{Scolnic2015} AB calibration
by adding the band-dependent offsets
$\Delta_{g,r,i,z,Y}=(0.020,0.033,0.024,0.028,0.011)$ mag, respectively \citep{Schlafly2018}. For the background-subtracted
aperture flux $f_b$ in nMgy, the calibrated AB magnitude and flux density are
\begin{equation}
 m_{\mathrm{AB},b}=22.5-2.5\log_{10}(f_b)+\Delta_b,
\end{equation}
\begin{equation}
 F_{\nu,b}=3.631\times10^{-3}\,f_b\,10^{-0.4\Delta_b}\ \mathrm{mJy}.
\end{equation}
We converted AB to Vega magnitudes\footnote{ Adopted Vega zero-point flux densities equal to $F_{\nu,0,b}^{\mathrm{Vega}}=(3976.90,3058.46,2471.09,2233.56,2123.61)$~Jy
for $g,r,i,z,Y$, respectively, from the SVO Filter Profile Service
(\texttt{CTIO/DECam.*\_old} passbands).} and obtained $r=21.60\pm0.09$, $i=20.18\pm0.05$,
$z=18.96\pm0.03$, and $Y=18.62\pm0.06$ mag (corresponding fluxes in Tab. \ref{tab:ir_photometry}).
At $g$-band the source was not detected, so we report an upper limit of $g>24.0$ mag.  
From these detections, \shell\, central source appears to be very red, probably result of a strong intrinsic absorption, together with a high interstellar extinction due to the low Galactic latitude (along \shell\, line of sight, $A_V\approx 6.6$ mag, \citealt{Schlafly11}). \\

The central source is also associated with a weak X-ray counterpart in the 4XMM-DR14 catalogue: XMM  observations provide EPIC fluxes in five different epochs, covering the 0.2--12 keV energy range through four different bands (Fig. \ref{fig:neowise}, lower panel). X-ray emission is faint but consistently detected, with most of the signal emerging at energies above a few keV (the hard emission), while the softer bands are affected by larger uncertainties. Given the sparse temporal sampling and the lack of dedicated timing observations, the available X-ray data do not allow us to search for pulsations or to assess possible variability. 
No X-ray emission has been detected from the extended component of \shell.
 
 %


\begin{table}[h!]
\caption{Radio Flux Densities of the central point source and the external ring.}                
\label{table:radio_flux_central}   
\centering                        
\begin{tabular}{cccc}      
\hline\hline               
Frequency	&	Flux Density	&	Error &	Survey \\
GHz & mJy & mJy & \\
\hline   
\noalign{\smallskip}
\multicolumn{4}{c}{ Central point source} \\
\noalign{\smallskip}
\hline
0.943&	1.86	& 0.25 &	ASKAP/EMU\\
1.3	&	1.67 &	0.19 &		MK-Lband\tablefootmark{a}  \\
2.62&   1.27 &	0.13 &	MK-S2band \\
3.06&	1.18 & 	0.12 &	MK-S4band\\
\hline
\noalign{\smallskip}
\multicolumn{4}{c}{External ring} \\
\noalign{\smallskip}
\hline
0.943&	3.64 &	0.39 &	ASKAP/EMU\\
1.3	&	2.32 &  0.25  &		MK-Lband  \\
2.62&   2.66 & 	0.31 &	MK-S2band \\
3.06&	2.13 & 0.26 &	MK-S4band\\
\hline
\hline                                  
\end{tabular}
\centering
\tablefoot{\tablefoottext{a}{\citealt{bor25a}}}
\end{table}


%

%

\begin{table}
\caption{Optical-IR fluxes of the central source of G266.18$-$1.15.}
\label{tab:ir_photometry}
\centering
\begin{tabular}{cccl}
\hline\hline
$\lambda_{\rm c}$ [$\mu$m] & $F_{\nu}$ [mJy] & $\sigma_{F_{\nu}}$ [mJy] & Band \\
\hline
 0.473 & $<9.1\times10^{-4}$ & --  & DECam $g ^*$\\
 0.642 & 7.0$\times10^{-3}$  & 0.6$\times10^{-3}$  &DECam $r$ \\
 0.784 & 20.9$\times10^{-3}$  & 1.0$\times10^{-3}$ &DECam $i$ \\
 0.926 & 58.1$\times10^{-3}$  & 1.8$\times10^{-3}$ &DECam $z$ \\
 1.009 & 75.6$\times10^{-3}$  & 3.9$\times10^{-3}$ &DECam $Y$ \\
1.25               & $<0.25$ & --  & 2MASS J$^*$ \\
1.65               & 0.52    & 0.08  & 2MASS H \\
2.17               & 0.68    & 0.11  & 2MASS $K_{\rm s}$ \\
3.4                & 1.38    & 0.04  & WISE W1 \\
3.54               &1.66  & 0.09 & IRAC1 [3.6] \\
4.49 &              2.69 & 0.17 & IRAC2 [4.5] \\
4.6                & 2.93    & 0.08  & WISE W2 \\
5.71               & 4.36 & 0.27 &IRAC3 [5.8] \\
7.84               & 8.64 & 0.36 & IRAC4 [8.0] \\
12                 & 10.52    & 0.30   & WISE W3 \\
22                 & 49.02    & 1.35   & WISE W4 \\
70                 & 394.69  & 50.58 & PACS 70 \\
160                & 371.00  & 87.20 & PACS 160 \\
\hline
\end{tabular}

\tablefoot{
$^*$ Upper limit.}
\end{table}



%

\subsection{The external ring}\label{sec:ring}

\begin{figure*}
   \centering
   \includegraphics[width=0.9\textwidth] {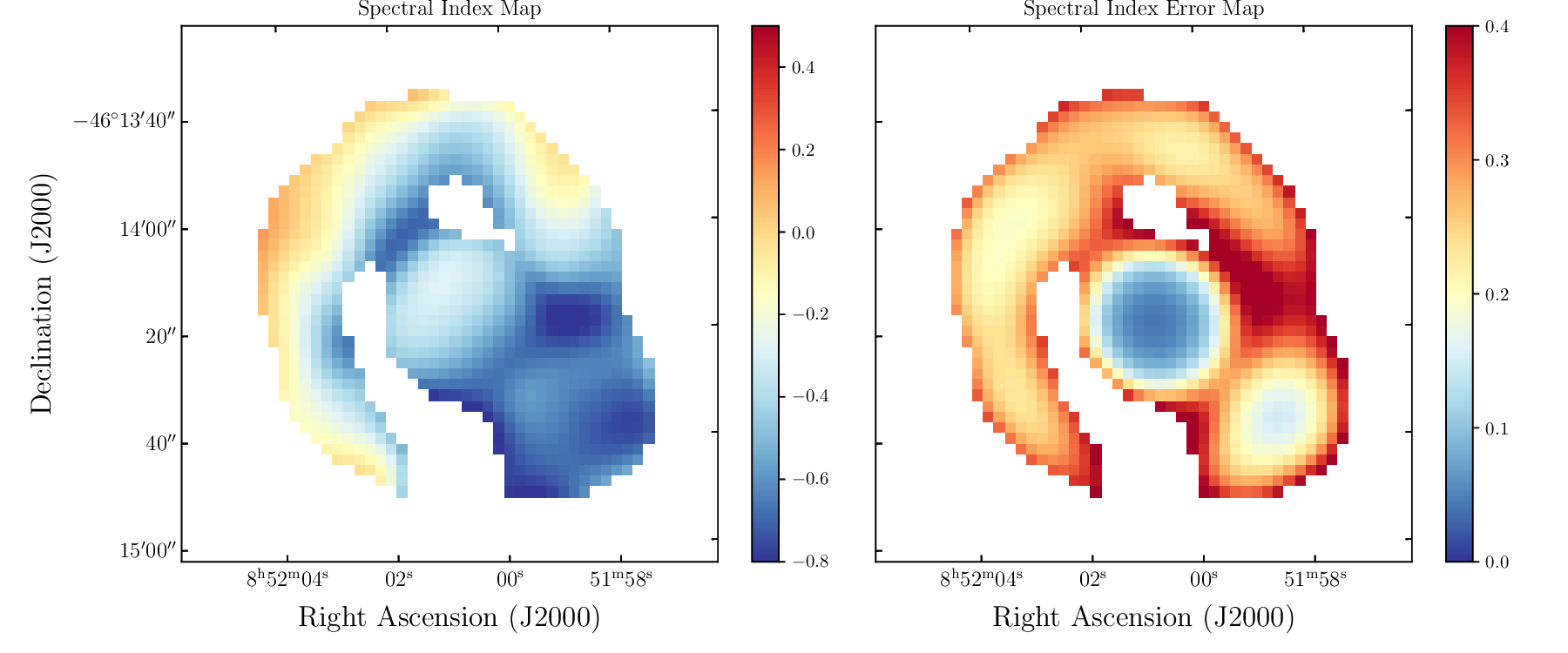}
      \caption{Spectral index map of G266.18-1.15 (left) and associated error map (right). The map has been constructed by fitting a power-law pixel by pixel. Pixels with brightness values below $2\sigma$  in any of the four bands have been masked.}
         \label{fig:spix_map}
   \end{figure*}

The extended component of \shell\, has a ring-like shape, slightly elongated in the NE-SW direction ($\sim$10\% at 1.3 GHz). The radio emission appears diffuse except for two bright spots over the south-western rim.\\ In Fig.\ref{fig:spix_map}, we show the spectral index map of the source ({\it left panel}) and the corresponding spectral index error map ({\it right panel}). These maps have been obtained following the same procedure used for calculating the spectral index of the central point source, on a pixel by pixel basis, after convolving the four radio maps available to the same beam size and re-gridding to the same pixel size (15\arcsec $\times$ 15\arcsec and 2\arcsec, respectively, and corresponding to the EMU/ASKAP map used as reference). Pixels with flux densities lower than $2\sigma$ in any of the four bands were masked. \\
From Fig.\ref{fig:spix_map}, we can confirm the spectral index value previously found for the central source ($\langle\alpha\rangle = -0.47 \pm 0.13$ in a 15\arcsec-radius circular region centred on the source) and notice that the value across the ring is not uniform. In particular, the SW spots mentioned above have an average $\alpha\sim -0.7$. Measuring the spectral indices of the two spots using only the MeerKAT maps, where they appear as two unresolved point sources, we found $\alpha < -1$ for both of them suggesting a contamination from an extragalactic source. Such hypothesis is supported by the presence in between the two spots of a bright point source visible only at 3.4\um and 4.6\um from \wise images (see Fig.\ref{fig:IR}), possibly associated with the dusty core of an active galactic nucleus (AGN).
From Fig.\ref{fig:IR}, we do not detect any emission co-spatial with the two bright radio spots in any IR band, apart from a faint emission at 12 \um, which can be  part of unrelated diffuse structures oriented transversally to the central object. This structure, visible also at 22\um, belongs to a more diffuse and morphologically complex structure located more externally to the source in the SW part of the region, which we attribute to the complex Galactic or local background environment rather than to the source itself.\\
Back to Fig.\ref{fig:spix_map}, the rest of the emission related to the ring component of \shell\, appears to have a much flatter spectral index. However, the high associated errors, caused by the faintness of the emission itself, hamper us from reaching any firm conclusion, and thus from having a clear indication of the underlying physical processes. For this reason, similarly to what has been done for the central source, we have determined an average  spectral index of the ring using its integrated flux density, measured in an emitting region that excludes the SW spots mentioned before. Flux densities were measured after subtracting the average background level, estimated in an annulus region surrounding the ring (Tab. \ref{table:radio_flux_central}). The associated uncertainty was estimated by adding in quadrature the background contribution, calculated as the background standard deviation multiplied by the square root of the area of the region expressed in synthesised beams, and the calibration uncertainty (10\% of the measured flux density for all maps). The average spectral index is found to be $\alpha= -0.30 \pm 0.12$ (Fig.\ref{fig:spix}, lower panel). 
It is worth mentioning that although the angular diameter of the ring ($\sim$86\arcsec) is well below the nominal maximum recoverable scales of both ASKAP and MeerKAT at the observing frequencies, the recovery of its low-surface-brightness emission may still be affected by differences in uv-coverage, surface-brightness sensitivity, and deconvolution between the datasets (e.g. \citealt{bor25a}). These effects could introduce additional systematic uncertainties in the integrated flux densities that are not fully accounted for by the formal fitting uncertainty, suggesting that the relatively flat spectral index measured for the ring should be interpreted with caution.\\
Taking this into account, such a result seems to point to an interpretation of a non-thermal emission, although it is still characterised by a significant uncertainty. Likewise
an interpretation of the ring as  thermal emission from ionised gas is not supported by the available IR observations. Indeed, as shown in  Fig.\ref{fig:IR}, the external ring component of \shell\, is not detected in either the \wise band (3.4, 4.6, 12 and 22 \um) or in any of the \herschel ones (70, 160, 250 and 350 \um).\\

\section{Discussion} \label{sec:discussion}

In this section, we investigate the possible origins of the multi-wavelength emission associated with \shell. 
We discuss both Galactic and extragalactic scenarios, evaluating the observational evidence in favour of and against each interpretation.


   \begin{figure}[h!]
   \sidecaption
   \includegraphics[width=0.8\hsize]{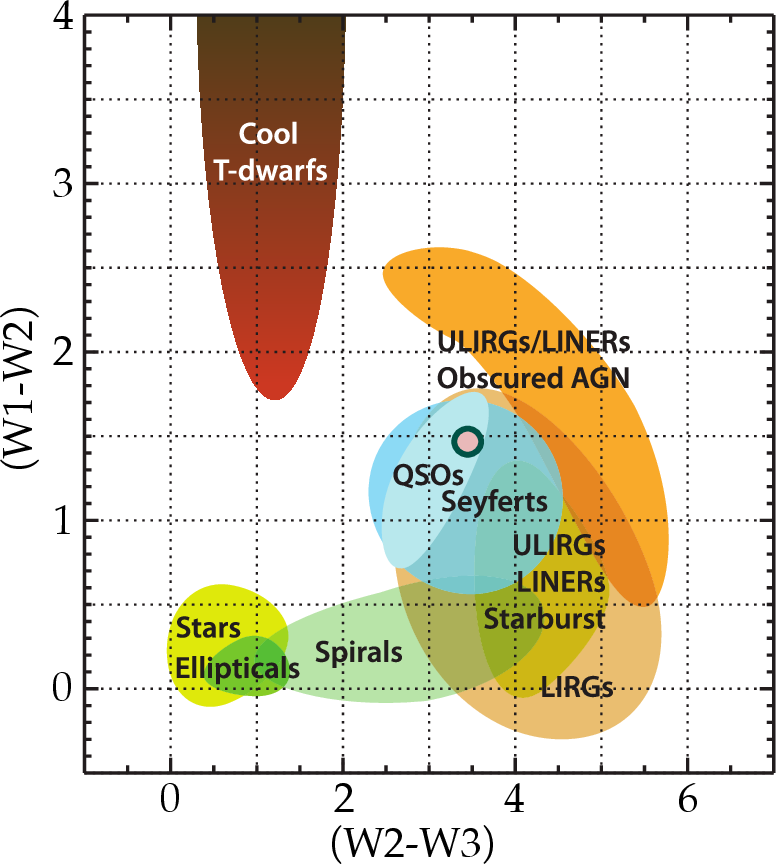}
      \caption{WISE colours of \shell\, plotted (light red dot) on the WISE colour-colour diagram from \cite{wise}.}
         \label{fig:color_central}
   \end{figure}
\subsection{Extragalactic scenarios}

From a first analysis, including the morphology and observed properties, \shell\,
seems to have an extragalactic origin. In particular, it resembles many known ORCs, which are generally defined as edge-brightened circular radio sources with $\sim$1 arcmin diameters, observed at radio bands without any known corresponding emission at other wavelengths; they have steep non-thermal spectral indices and a central galaxy visible in the optical \citep{Norris25}. 
Leading interpretations suggest that these structures are rings of emission produced by shocks interacting with a population of quiescent electrons, possibly triggered by SMBH mergers, galaxy mergers, starburst events, or other violent phenomena \citep{Dolag2023, Shabala2024, Coil2024}.\\

In this framework, \shell\, is morphologically similar to e.g. ORC J1656+2726 (ORC4; \citealt{nor21a}), in which the central radio source is associated with a very red, dusty galaxy at $z\sim0.39$.
In our case, we cannot unambiguously identify the central source as a distant galaxy. We know that AGN IR colors can mimic those of YSOs (or post-AGB stars; \citealt{Pennock2022}), as well as the detected IR variability could be interpreted as signature of an AGN presence, possibly driven by the reverberation of the dusty torus in response to accretion disk fluctuations. Thus to assess this possible scenario, we plotted the source on a WISE colour-colour diagram (\citealt{wise}; see Fig. \ref{fig:color_central}). Based on its colours ($W1-W2=1.46$, $W2-W3=3.24$), the source is located within the QSO/Seyfert region, adjacent to the area populated by obscured AGNs. A high-redshift obscured AGN would indeed account for the faintness of the central object at optical wavelengths (taking into account also the high extinction along the Galactic Plane line of sight; see Section \ref{sec:central_source}). 
 If related to a high-z $(0.5<z<5)$ obscured quasar (AGN), then the ring would have a radius of ~250-350 kpc (depending on redshift), which is still consistent with an ORC type scenario \citep{norris2022}.\\
 
 Following \citet{Mao}, we estimated the ratio of the flux densities  of the central source at 70\um and 24\um (we used WISE W4 flux) finding a value of log$_{10}(S_{70}/S_{24})\sim0.9$, which is too high for an AGN and seems to point to a starburst galaxy scenario or to a scenario where both components are present and AGN contribution at 70\um is probably negligible. On the other hand, if the radio emission of the central galaxy is generated by star formation, this indicates a star formation rate \citep{bell} of about 3300 M$_\odot$/yr at z=1, or $\sim$700 M$_\odot$/yr at z=0.5, using a $\Lambda$CDM model, with $H_0$=67.4 km/s/Mpc and $\Omega_M$=0.315, \citep{Planck2018} and a K-correction 
$L_{1.4}^{\rm rest}=L_{1.4}^{\rm obs}(1+z)^{-(1+\alpha)}$ . Such high star formation rates are unusual, exceeding those typically observed in nearby star-forming disks \citep{Kennicutt2012}, but are seen in some ULIRGs and HyperLIRGs. Therefore, the extreme SFR inferred under the assumption that the radio emission is entirely powered by star formation does not by itself rule out a starburst interpretation, but it would place the source among the most extreme IR-luminous systems.
For such an extreme SF-system, we could suppose that the ORC-ring origin could be related to a SF-shock driven ejecta.\\
 Also the FIR-Radio Correlation value ($q_{70}=log_{10}(S_{70_{\mu m}}/ S_{1.4GHz})$ found to be equal to 2.37, corresponds to the ULIRGs expected values in the same 0.5--1.0 redshift range (see Fig. 9 in \citealt{Mao}).\\
 However, the relatively flat spectral index of the central source, $\alpha= -0.39 \pm 0.12$, strongly disfavors a scenario in which the radio emission is powered solely by star formation, as star-forming galaxies typically exhibit significantly steeper radio spectra ($\alpha \approx -0.7 / -0.8 $; \citealt{Ocran}). This suggests that an additional emission mechanism, most plausibly associated with AGN activity, makes a substantial contribution to the observed radio continuum.
 ULIRGs and HyLIRGs are often composite systems, in which the relative contribution of SF and AGN activity may vary substantially from source to source \citep{ULIRG}. In the case of \shell, the WISE colours of the central source, its very red optical–IR appearance, the mid-infrared variability, the X-ray emission and the relatively flat radio spectral index collectively support the presence of a heavily obscured AGN, while the FIR emission may also include a substantial contribution from star formation.\\
 
\begin{figure}[h!]
   \centering
   \includegraphics[width=\hsize]{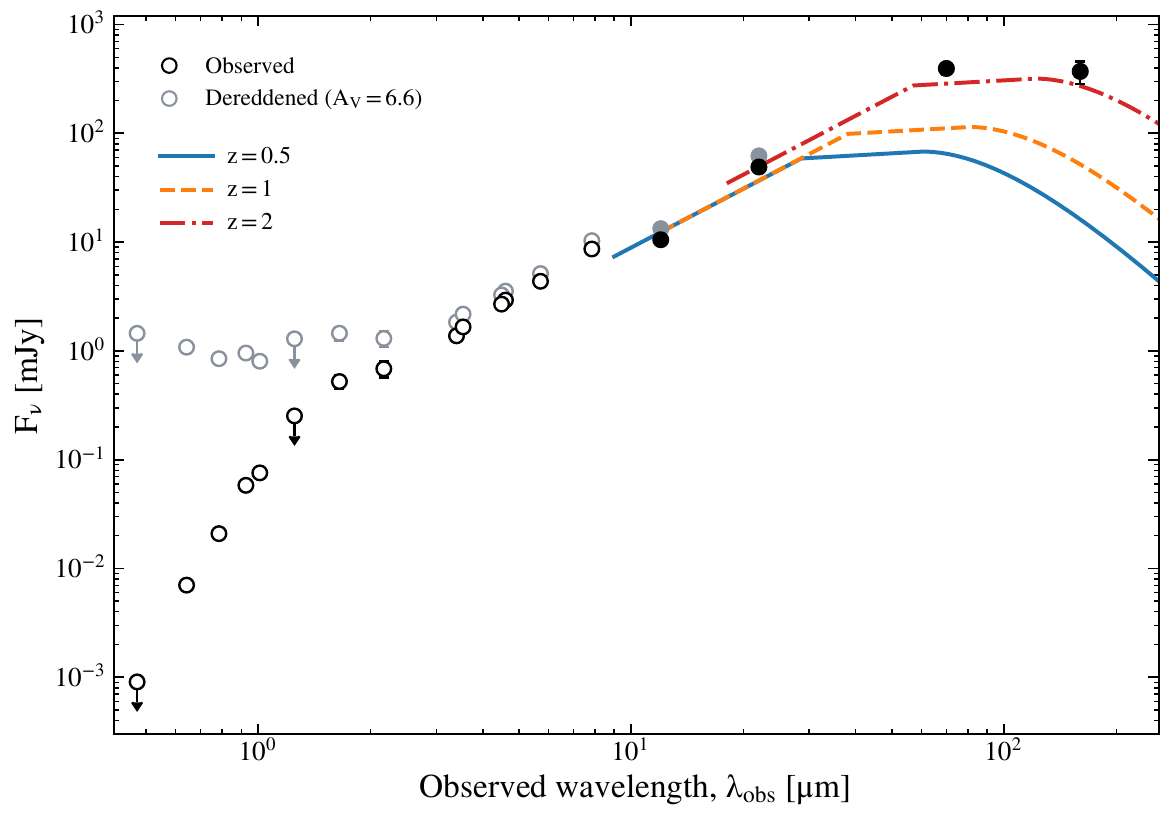}
      \caption{ Optical-to-FIR SED of the central source of \shell, compared with the mean intrinsic AGN SED of \citet{Mullaney2011}, shown for three representative redshifts: $z=0.5$ (blue solid line), $z=1$ (orange dashed line), and $z=2$ (green dash-dotted line). Observed flux densities are shown with black symbols, where downward arrow indicates the upper limits. Filled symbols identify measurements included in at least one of the fits, while open circles indicate those excluded. Dereddened flux densities are reported with gray symbols: to correct for foreground  Galactic extinction, we adopted $A_V$ = 6.6 mag and a $R_V$ = 3.1 and the wavelength-dependent extinction law of \citet{Gordon23}, which,  providing a self-consistent description of the average Milky Way extinction from 0.0912 \um to 32 \um, allows us to apply a single prescription across the DECam, 2MASS, Spitzer/IRAC, and WISE bands. }
         \label{fig:ir_sed}
   \end{figure}

To further investigate this scenario, we attempted to estimate the photometric redshift of the putative AGN by fitting the optical-to-FIR spectral energy distribution (SED) of the \shell\ central component (Table~\ref{tab:ir_photometry}). No robust solution could be obtained. First, the source lies behind a large column of Galactic dust ($A_V = 6.6$\,mag), so the extinction corrections at optical wavelengths are very large (see Fig.~\ref{fig:ir_sed}). At this level of reddening, even modest systematic uncertainties in $A_V$ or in the adopted extinction law translate into large errors on the dereddened fluxes (e.g. a factor of $\sim$1.5 in the $r$ band for $\Delta A_V = 0.5$\,mag). These errors affect precisely the wavelengths where the SED shape is most sensitive to redshift, which makes the dereddened optical photometry an unreliable redshift diagnostic.
Once dereddened, the optical-to-NIR SED is smooth and nearly flat in $F_\nu$ (0.8--1.5\,mJy from the $r$ to the $K_s$ band), and it rises steeply from the mid- to the far-infrared. It shows no strong spectral feature (e.g. a Balmer break, the 1.6\,\um\ stellar bump, or PAH emission) that could anchor the rest-frame wavelength scale. As a result, the fit suffers from a strong degeneracy between redshift and dust temperature, for both the warm AGN and the cold dust components. This degeneracy cannot be broken with broadband photometry alone. It requires independent information, such as the spectroscopic identification of emission or absorption features (e.g. through near- or mid-infrared spectroscopy, or (sub)millimetre line observations).
Finally, we did not account for any extinction intrinsic to the source, although the available evidence strongly supports its presence.
 
Thus, based on the previous considerations, we compared the far-infrared component of the SED (less affected by Galactic extinction), with the mean intrinsic AGN template of \citet{Mullaney2011}. The latter is described in the range 6-100\um by a broken power-law followed by a modified-blackbody decline towards longer wavelengths (see parametrisation in their Eq.1). We assumed a $T_{BB}\simeq80$K (in order to have the peak of the modified black-body curve at $\sim$40\um) and considered three representative redshifts ($z=0.5$, 1, and 2), shifting the template to the corresponding rest-frame wavelengths and independently optimising its normalisation through a $\chi^2$ minimisation. Only photometric measurements falling within the wavelength range covered by the template were included in each fit. \\
As shown in Fig.~\ref{fig:ir_sed}, the AGN-only model provides a poor description of the observed SED at $z=0.5$ and $z=1$, significantly underestimating the flux densities measured in the Herschel bands at 70 and 160 $\mu$m. Such a far-infrared excess suggests the presence of an additional cold-dust component, potentially associated with enhanced star formation in the host galaxy. At $z=2$, the agreement improves considerably, although the comparison becomes less constrained, as the WISE W3 band falls outside the rest-frame wavelength range of the template. Therefore, while the observed SED is consistent with a composite system hosting an obscured AGN and a substantial cold-dust component, a higher-redshift AGN-dominated scenario cannot be excluded.\\
Based on this evidence, we suggest that the central object may thus be a Dust-Obscured Galaxy (DOG), a class of objects characterised by extremely high IR-to-optical ratios.  Notably, DOGs are often weak X-ray emitters due to Compton-thick obscuration, which is in agreement with the weak emission detected in the XMM-EPIC image \citep{riguccini2019}.\\
Finally, the spectral index of the ring ($\alpha\sim -0.3$) is significantly flatter than those of known ORCs (up to $-0.9$, see e.g. \citealt{bor24}). This possibly indicates a different physical mechanism at work or an evolutionary effect (potentially the ring could be in its early evolutionary stages). \\
Therefore \shell\, appears to fit the ORC classification well except for the  relatively flat spectral index of the ring, and the lack of firm identification of the central source as a galaxy and its redshift. Because of this, we consider this source to be an ORC candidate.

\subsection{Galactic scenarios}

In this section, we investigate alternative scenarios for the origin of \shell, under the assumption that it is located within the Milky Way, including, in view of the complexity of the field and its peculiar location, the possibility of \shell\, being associated with the Vela Jr SNR.

\subsubsection{The relationship to Vela Jr}\label{sec:vela_centre}
By expanding the field of view with a simple zoom-out centered on the source (Fig.\ref{fig:main}, left panel), it becomes evident that \shell\, is located, at least in projection, within the supernova remnant Vela Jr, which forms part of the broader and morphologically complex Vela region. Notably, at a separation of only a few arcminutes lies the central compact object (CCO, named CXOU J085201.4-461753; see \citealt{Becker2006}; \citealt{Ho2026} and references therein): its hard X-ray spectrum and a high X-ray-to-optical flux ratio,  make it a strong candidate neutron star associated with the progenitor explosion of Vela Jr. CXOU J085201.4-461753  position,  recently refined by \citet{Camilloni} based on eROSITA data, is RA=08$^h$52$^m$01$^s$.42 and Dec.=-46\degree17\arcmin54\arcsec.52,  3\arcmin.6 away from \shell\, central source. \\
Similarly to \citet{Camilloni} and using 0.9 GHz-radio map, we determined the geometric centre of Vela Jr, which likely identifies the possible SN explosion locus, by fitting the north to northeastern part of the remnant and locating it at RA=08$^h$52$^m$07$^s$ (\pom1$^s$), Dec.=-46\degree20\arcmin06\arcsec (\pom19\arcsec), 5\arcmin.89 away from \shell\, central object. 
 
Considering the latest Vela Jr distance determination (1.4 kpc, \citealt{Suherli2026}) and an age inferred between 2400 and 5100 yr \citep{2015Allen}, this would result in a tangential component of \shell\, proper motion velocities of the order of hundreds of km/s, i.e. $\sim500$ km/s and $\sim1,000$ km/s, respectively. Assuming a typical interstellar sound speed of $\sim 10$km s$^{-1}$ (characteristic of a warm interstellar medium; e.g. \citealt{Draine_ISM}), such velocities correspond to a highly supersonic motion with a Mach number $M \gtrsim 50$. Observationally, this would inevitably drive a strong bow-shock and lead to a significant elongation of the extended structure along the direction of motion, which strongly contradicts the highly symmetric, ring-like morphology observed in our radio data. Therefore the association with Vela Jr seems very unlikely.\\

Finally, if \shell\, was associated with the explosion of the Vela Jr progenitor, then the ring structure could be explained as the remnant of the supernova, which would mean a front moving at less than 100 km/s (in both the scenarios previously commented in terms of distance and age of Vela Jr) to cover the observed angular distance of 43\arcsec, which is much lower than typical expansion velocities of a young SNR.

\subsubsection{Evolved star}
At radio frequencies, \shell\, morphology resembles that of some evolved massive stars, such as LBVs (e.g. \citealt{Duncan}; \citealt{Umana2005}, 2011; \citealt{BuemiHRCar}) or  Wolf Rayet stars (WR; e.g. \citealt{Cappa2002}, 2008, Buemi et al., in prep). In these stars, the occurring mass-loss processes can lead to the formation of circumstellar shells made of ionised gas around the central object, which are observable at radio frequencies. In this context, the observed ring-like shape would be the result of episodic outbursts or the accumulation of material by the action of different wind regimes.\\
As a first step, we explored the possibility of reproducing the infrared SED of the central component of \shell\, with a hot, evolved massive star surrounded by circumstellar material. In this framework, the SED can be reasonably reproduced by combining a heavily reddened stellar photosphere with multiple dust components at different temperatures, potentially associated with previous mass-loss episodes. However, such a model involves several poorly constrained free parameters, including the stellar effective temperature, distance, extinction (interstellar and intrinsic), and temperatures and relative contributions of the circumstellar dust components. Given the limited photometric coverage, these parameters are highly degenerate, allowing a satisfactory fit to be obtained through different combinations of physically plausible values. Therefore, although the observed SED can be reasonably reproduced with a stellar model, the goodness of the fit alone cannot be considered conclusive evidence in favour of an LBV/WR. \\

Observationally, two factors argue against the LBV scenario: the lack of IR emission from the ring and the measured values of the spectral index of the central object. Typically, in LBVs the IR emission from the ring (in this case interpreted as an expanding shell) is prominent, being associated with the presence of warm or even hot dust. Moreover, the spectral index of an LBV shell is generally flat ($\alpha\sim-0.1$), due to the free-free thermal emission from the ionised gas component and, while it may still be consistent with \shell\, results owing to the large uncertainty ($-0.30 \pm 0.12$), the spectral index of the central source ($-0.39 \pm 0.12$) is not compatible with the typical value of $\alpha \sim$0.6 expected from a thermal stellar wind \citep{Panagia_Felli1975}.
These elements rule out this scenario.\\

As for the WR star scenario, \citet{Dougherty_WR} analysed the spectral index of 23 WR stars, finding both thermal and non-thermal emitters. In particular, non-thermal emission was found in $\sim$40\% of their sample and most of them identified as binary systems with ongoing wind collisions. 
This scenario could be supported by the negative spectral index found for \shell\, central source and its detection at X-ray frequencies.\\
While this could explain the nature of the central source, the origin of the ring component remains doubtful.
In general, the absence of IR emission from the WR shell is frequently observed, very likely due to the concurrence of factors such as the intense UV radiation emitted by the star and its fast stellar wind (of the order of thousands $\mathrm{km\,s^{-1}}$), which destroy and sweep up the dust from mass-loss episodes of previous evolutionary stages \citep{Crowther_07}.
WR shells have been detected in radio in only a few cases (e.g. \citealt{Cappa2002}, \citealt{BradleyWR16} and \citealt{BradleyWR40}) and are typically explained with ongoing thermal processes, being the stellar wind bubble. 
Only recently, \citet{Prajapati2019} reported the first detection of radio non-thermal emission from the ring nebula of the WR G2.4+1.4, suggesting that in these environments the acceleration of relativistic particles takes place. 
Unfortunately, due to the limited angular resolution of the available data, it is not possible to assess in a reliable manner if  the average spectral index value of \shell\, ring is the result of a sort of clumpiness of the ionised gas, in which spots of non-thermal emission are embedded in diffuse thermal ones.

\subsubsection{Supernova Remnant}
Supernova remnants (SNRs) are among the most prominent Galactic synchrotron emitters at radio wavelengths. The non-thermal spectral indices measured for both components of \shell\, therefore lead us to consider an SNR-related scenario. In this framework, the ring-like extended emission would trace the SNR shell, while the central source could be interpreted as a very compact pulsar wind nebula (PWN) or, alternatively, a radio-loud magnetar. Such an interpretation would account for the lack of optical and infrared counterparts to the extended shell, as well as for the X-ray emission detected from the central component.\\ Although the spectral index of the central source is very close to the values typically observed in both radio-loud magnetars ($\sim-0.4$; see \citealt{Torne2015}) and PWNe \citep{Reynolds2012}, the available data do not allow us to discriminate between these two scenarios. Indeed, based only on single-epoch, non-simultaneous radio observations and sparse X-ray coverage, we cannot determine whether the central source exhibits pulsations, as expected for a magnetar, or whether it is instead a compact PWN. 
However recently, \citet{Ibrahim} reported  a radio-loud magnetar associated with a diffuse, ring-like emission feature, assumed to be likely the associated SNR.\\

To further explore PWN/SNR as possible Galactic scenario, we reconsidered the SED of the central source of \shell. Extrapolating the observed radio power law to infrared frequencies, we find that synchrotron emission alone cannot account for the strong infrared excess, with the observed flux densities exceeding the predicted values by more than three orders of magnitude. Such an excess could be reproduced by a combination of modified blackbody components at different dust temperatures. However, as already discussed for the LBV/WR scenarios, the large number of poorly constrained and potentially degenerate parameters, including distance, extinction, and dust temperatures, allows considerable flexibility in reproducing the observed SED. Therefore, a satisfactory SED fit alone cannot be considered as conclusive evidence supporting this scenario.\\

\begin{figure}
    \centering
    \includegraphics[width=\linewidth]{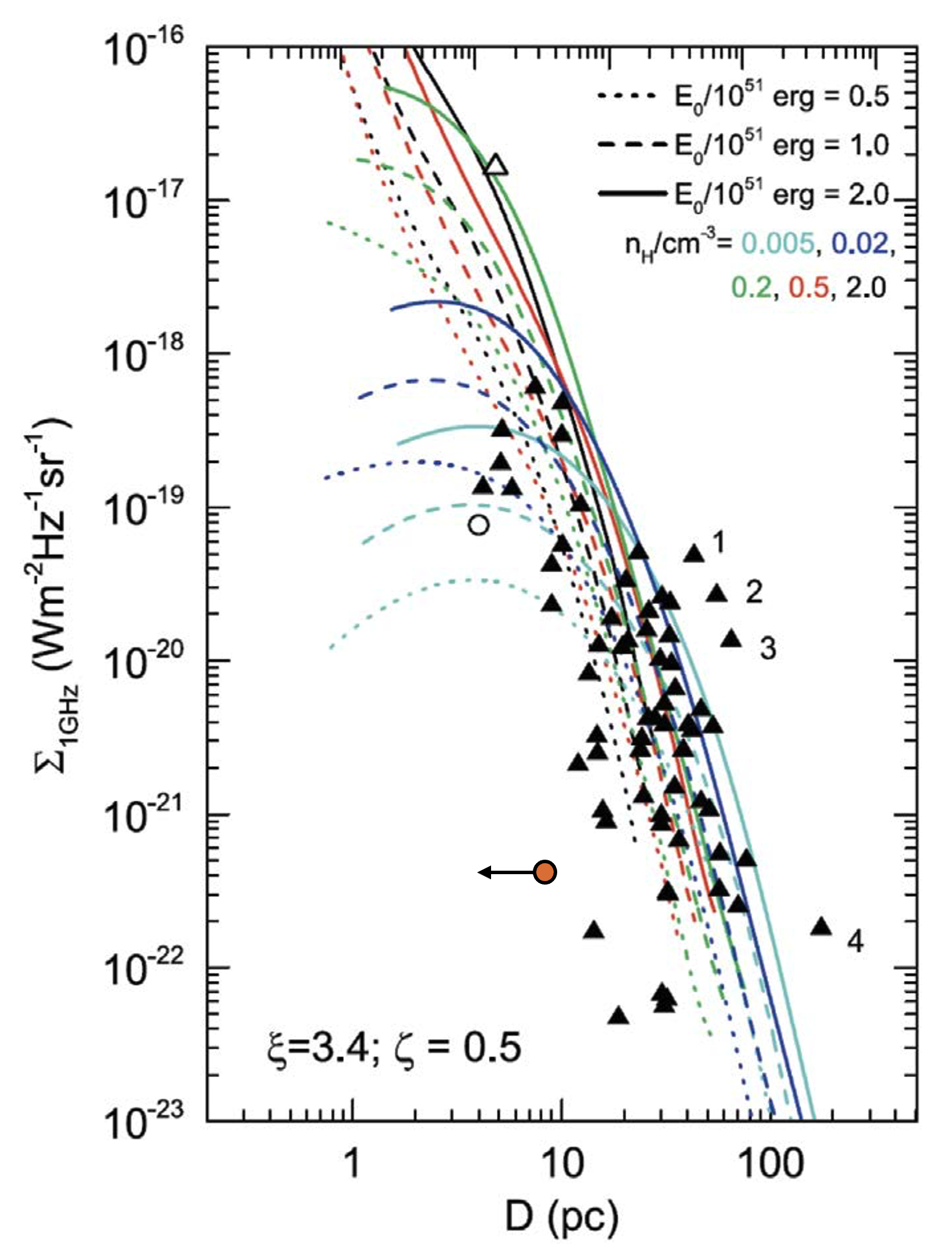}
    \caption{Radio surface brightness-to-diameter
diagram for SNRs from \citet{Urosevic2022}. Theoretically derived SNR evolutionary paths are reported with different line styles (see legend) corresponding to the different ambient densities of
the circumstellar environment, n$_H$, and explosion
energies, E$_0$.   \shell\, position is reported with a orange filled dot, with the assumption of a maximum distance of 20 kpc. }
    \label{fig:snr_diagram}
\end{figure}

We tried a different approach. At \shell\, Galactic longitude, we can assume that the Milky Way extends up to about 20 kpc from the Sun \citep{Churchwell2009}. Thus, assuming that it is a Galactic source, this would be a reasonable upper limit for \shell\, distance.
We can determine the evolutionary stage of \shell\, using the $\Sigma$-D relationship \citep{Urosevic2022}: adopting the flux density at 0.943 GHz as a good approximation of that at 1 GHz, we obtained a total S$_{943MHz}$= 5.5 mJy (see Table \ref{table:radio_flux_central}), which leads to a $\Sigma=4.07 \times 10^{-22} W Hz^{-1} m^{-2} sr^{-1} $ assuming the flux density distributed over a region of diameter D = 8.34 pc at 20 kpc distance. 
Positioning \shell\, on the diagram (Fig. \ref{fig:snr_diagram}), it would be located on the  bottom-left side of the tracks, suggesting a young SNR in free expansion phase, possibly characterised by a very low explosion energy and expanding into a very low-density environment. 
Following the low-energy supernova scenario, we can assume an initial expansion velocity of the ejecta of the order of 5,000 km s$^{-1}$, which means that the SNR would reach that extension in about 800 yr.
This estimate would be consistent with the interpretation of \shell\, as a young supernova remnant \citep{Vink_SNR}. It is worth noting that we have adopted an upper limit for the distance. Any smaller distance would imply a younger SNR, shifting its position further towards the left region of the diagram, increasingly away from the standard distribution. \\
At the same time, the form of the radio spectrum can be used as a method to identify the evolutionary stage of the possible SNR: following \citet{Urosevic2022}, although a relatively shallow spectral index, with $\alpha > -0.5$, may be theoretically expected for young SNRs, such values have not yet been detected observationally. Young SNRs are, instead, generally observed to have spectra significantly steeper than that measured for the ring component of \shell. 

\section{Summary and conclusions} \label{sec:conclusions}

We have presented a multi-wavelength study of the enigmatic radio source G266.18-1.15, originally identified as an unclassified ring-like source in SMGPS. The source lies in projection within the complex Vela region and consists of a central radio point source surrounded by a diffuse, nearly circular radio ring with a radius of $\sim43''$.

Using ASKAP/EMU observations at 0.943 GHz and MeerKAT observations at 1.3, 2.62, and 3.06 GHz, we measured the radio flux densities of both the central source and the extended ring. The central component shows a clearly non-thermal spectrum, with $\alpha=-0.39 \pm 0.12$. The ring component has a flatter average spectral index, $\alpha=-0.30\pm0.12$, although the large uncertainty associated with its low surface brightness prevents a firm conclusion on the physical origin of the emission. \\
The multi-wavelength properties provide important constraints on the nature of the system. The central source, which is particularly red, is detected in the near- and mid-infrared, as well as in the Herschel bands at 70 and 160 $\mu$m. The NEOWISE light curves reveal significant, correlated variability in the W1 and W2 bands, with an amplitude of approximately 0.5 mag over several years.  
It has a faint optical counterpart, consistent with the high extinction along this low-latitude line of sight: our DECaPS2 aperture photometry confirms its extremely red optical colours, with detections in the $r$, $i$, $z$, and $Y$ bands and only an upper limit in $g$. Finally, it is weakly detected in X-rays. 
In contrast, the radio ring has no clear counterpart at any other available frequencies.\\

We first explored an extragalactic interpretation. The morphology of \shell\, resembles that of ORCs, with a ring-like radio structure surrounding a central source. The WISE colours of the central object place it in the QSO/Seyfert region, close to the locus of obscured AGNs. This interpretation is also supported by the strong infrared emission, the faint optical and X-ray counterparts, and the significant long-term mid-infrared variability.  These properties are consistent with a composite system hosting an obscured AGN and a substantial dust component associated with star formation, possibly a Dust-Obscured Galaxy (DOG).
Unfortunately, the redshift of the putative host galaxy cannot be constrained with the available photometry. The large Galactic extinction ($A_V = 6.6$\,mag) makes the dereddened optical fluxes unreliable as a redshift diagnostic, and the lack of strong spectral features in the optical-to-far-infrared SED results in a degeneracy between redshift and dust temperature that broadband photometry alone cannot break. However, we compared the observed FIR SED (where Galactic extinction is negligible) with the intrinsic AGN templates of \citet{Mullaney2011}, finding that an AGN-only model at $z=0.5$–1 cannot adequately reproduce the FIR emission, suggesting an additional cold-dust component, possibly associated with star formation in the host galaxy. At $z=2$, the agreement improves, although fewer photometric measurements constrain the fit.\\ 
 The main difficulty with this interpretation is the relatively flat spectral index of the ring compared with confirmed ORCs, although the large uncertainty leaves room for different physical conditions or evolutionary effects.\\

Among the Galactic alternatives, the lack of infrared emission from the ring, together with the non-thermal radio properties, disfavours an interpretation in terms of a thermal circumstellar shell around an evolved massive star, such as an LBV. In particular, the spectral index of the central source is incompatible with the thermal free-free emission expected from an ionised stellar wind ($\alpha \simeq +0.6$). A Wolf-Rayet scenario cannot be completely excluded, since non-thermal radio emission and hard X-rays are observed in colliding-wind WR binaries, but the origin of the ring would remain unclear. In both cases, modelling the infrared SED with a reddened stellar photosphere and circumstellar dust involves too many degenerate parameters (effective temperature, distance, extinction, and dust temperatures) to provide a discriminating test.\\

An independent Galactic SNR scenario remains possible but unlikely. In this case, the ring would trace the SNR shell, while the central point source could be either a very compact PWN or a radio-loud magnetar. This interpretation would naturally explain the lack of optical and infrared counterparts to the extended shell, as well as the X-ray emission from the central component. However, the available radio observations are single-epoch and non-simultaneous, and the X-ray coverage is sparse; therefore, we cannot test for pulsations or variability, which would be essential to distinguish between a magnetar and a compact PWN. 
Furthermore, the strong infrared excess of the central source cannot be explained by extrapolating the observed radio synchrotron spectrum, requiring an additional emission component, potentially associated with dust at different temperatures. However, the degeneracy among the parameters involved in modelling this emission prevents the SED from providing a conclusive test of this scenario.
From the radio surface-brightness–diameter ($\Sigma$–D) diagram, even assuming an upper distance limit of 20 kpc, G266.18-1.15 would occupy an unusual position towards the lower-left region of the diagram, suggesting a very young remnant, possibly associated with a low-energy explosion in a low-density environment. In addition, the radio spectral index measured for the ring is flatter than those typically observed in young SNRs, making this scenario uncertain. \\

We also considered whether G266.18-1.15 could be physically associated with the Vela Jr SNR. This interpretation appears unlikely. The position of the source with respect to the estimated geometrical centre of Vela Jr would require a relatively high transverse velocity for the central object, while no clear morphological evidence for such motion, such as a bow shock or an elongated nebula, is observed. Moreover, if the ring were associated with the Vela Jr explosion, its inferred expansion velocity would be much lower than expected for a young SNR.\\

\shell\, remains a puzzling source. Both an extragalactic ORC-like interpretation and a young Galactic SNR scenario  remain viable, but the balance of the current evidence favours classifying \shell\, as a strong ORC candidate. Deeper, higher-sensitivity radio observations over a broader frequency range, together with polarimetry  of the central source, will be crucial to establish its true nature. Dedicated deeper optical and near-infrared observations, particularly spectroscopy capable of identifying characteristic emission or absorption features, would be essential to establish the nature and redshift of the putative host galaxy. If confirmed as an ORC, \shell\, could represent an unusual member of this emerging class, potentially extending the range of observed radio spectral properties and providing further constraints on the physical mechanisms responsible for the formation of these enigmatic structures.

\begin{acknowledgements}
 CB acknowledges financial support from INAF – Ricerca
Fondamentale 2024 Mini Grant program (Ob. Fu.
1.05.24.07.02), from grant CEX2021-001131-S funded by
MICIU/AEI/ 10.13039/501100011033 and from grant
INFRA24023 (CSIC4SKA) funded by CSIC. 
This publication makes use of data products from the Wide-field Infrared Survey Explorer, which is a joint project of the University of California, Los Angeles, and the Jet Propulsion Laboratory/California Institute of Technology, funded by the National Aeronautics and Space Administration.      
This publication also makes use of data products from the Two Micron All Sky Survey, which is a joint project of the University of Massachusetts and the Infrared Processing and Analysis Center/California Institute of Technology, funded by the National Aeronautics and Space Administration and the National Science Foundation. This research has made use of data obtained from the 4XMM XMM-Newton serendipitous source catalogue compiled by the XMM-Newton Survey Science Centre consortium.

Part of the data published here have been reduced using the CARACal pipeline, partially supported by ERC Starting grant number 679627 “FORNAX”, MAECI Grant Number ZA18GR02, DST-NRF Grant Number 113121 as part of the ISARP Joint Research Scheme, and BMBF project 05A17PC2 for D-MeerKAT. Information about CARACal can be obtained online under the URL: https://caracal.readthedocs.io
\end{acknowledgements}

%
\bibliographystyle{aa} 
\bibliography{biblio} 

@ARTICLE{norris11,
       author = {{Norris}, Ray P. and {Hopkins}, A.~M. and {Afonso}, J. and {Brown}, S. and {Condon}, J.~J. and {Dunne}, L. and {Feain}, I. and {Hollow}, R. and {Jarvis}, M. and {Johnston-Hollitt}, M. and {Lenc}, E. and {Middelberg}, E. and {Padovani}, P. and {Prandoni}, I. and {Rudnick}, L. and {Seymour}, N. and {Umana}, G. and {Andernach}, H. and {Alexander}, D.~M. and {Appleton}, P.~N. and {Bacon}, D. and {Banfield}, J. and {Becker}, W. and {Brown}, M.~J.~I. and {Ciliegi}, P. and {Jackson}, C. and {Eales}, S. and {Edge}, A.~C. and {Gaensler}, B.~M. and {Giovannini}, G. and {Hales}, C.~A. and {Hancock}, P. and {Huynh}, M.~T. and {Ibar}, E. and {Ivison}, R.~J. and {Kennicutt}, R. and {Kimball}, Amy E. and {Koekemoer}, A.~M. and {Koribalski}, B.~S. and {L{\'o}pez-S{\'a}nchez}, {\'A}. R. and {Mao}, M.~Y. and {Murphy}, T. and {Messias}, H. and {Pimbblet}, K.~A. and {Raccanelli}, A. and {Randall}, K.~E. and {Reiprich}, T.~H. and {Roseboom}, I.~G. and {R{\"o}ttgering}, H. and {Saikia}, D.~J. and {Sharp}, R.~G. and {Slee}, O.~B. and {Smail}, Ian and {Thompson}, M.~A. and {Urquhart}, J.~S. and {Wall}, J.~V. and {Zhao}, G.-B.},
        title = "{EMU: Evolutionary Map of the Universe}",
      journal = {\pasa},
         year = 2011,
        month = aug,
       volume = {28},
       number = {3},
        pages = {215-248},
          doi = {10.1071/AS11021},
archivePrefix = {arXiv},
       eprint = {1106.3219},
 primaryClass = {astro-ph.CO},
       adsurl = {https://ui.adsabs.harvard.edu/abs/2011PASA...28..215N}
}

@ARTICLE{bor25b,
       author = {{Bordiu}, C. and {Bufano}, F. and {Umana}, G. and {Rizzo}, J.~R. and {Spingola}, C. and {Trigilio}, C. and {Loru}, S. and {Filipovic}, M.~D. and {Buemi}, C. and {Cavallaro}, F. and {Cerrigone}, L. and {Leto}, P. and {Ingallinera}, A. and {Riggi}, S. and {Ruggeri}, A.~C. and {Smeaton}, Z. and {Woudt}, P.~A.},
        title = "{MeerKAT discovery of 164 compact radio rings towards the Galactic plane}",
      journal = {\mnras},
         year = 2025,
        month = nov,
       volume = {543},
       number = {4},
        pages = {3708-3730},
          doi = {10.1093/mnras/staf1667},
archivePrefix = {arXiv},
       eprint = {2509.20289},
 primaryClass = {astro-ph.GA},
       adsurl = {https://ui.adsabs.harvard.edu/abs/2025MNRAS.543.3708B}
}

@ARTICLE{bor25a,
       author = {{Bordiu}, C. and {Riggi}, S. and {Bufano}, F. and {Cavallaro}, F. and {Cecconello}, T. and {Camilo}, F. and {Umana}, G. and {Cotton}, W.~D. and {Thompson}, M.~A. and {Bietenholz}, M. and {Goedhart}, S. and {Anderson}, L.~D. and {Buemi}, C.~S. and {Chibueze}, J.~O. and {Ingallinera}, A. and {Leto}, P. and {Loru}, S. and {Mutale}, M. and {Rigby}, A. and {Trigilio}, C. and {Williams}, G.~M.},
        title = "{The SARAO MeerKAT Galactic Plane Survey extended source catalogue}",
      journal = {\aap},
         year = 2025,
        month = mar,
       volume = {695},
          eid = {A144},
        pages = {A144},
          doi = {10.1051/0004-6361/202450356},
archivePrefix = {arXiv},
       eprint = {2502.15640},
 primaryClass = {astro-ph.GA},
       adsurl = {https://ui.adsabs.harvard.edu/abs/2025A&A...695A.144B}
}

@ARTICLE{bor24,
       author = {{Bordiu}, C. and {Filipovi{\'c}}, M.~D. and {Umana}, G. and {Cotton}, W.~D. and {Buemi}, C. and {Bufano}, F. and {Camilo}, F. and {Cavallaro}, F. and {Cerrigone}, L. and {Dai}, S. and {Hopkins}, A.~M. and {Ingallinera}, A. and {Jarrett}, T. and {Koribalski}, B. and {Lazarevi{\'c}}, S. and {Leto}, P. and {Loru}, S. and {Lundqvist}, P. and {Mackey}, J. and {Norris}, R.~P. and {Payne}, J. and {Rowell}, G. and {Riggi}, S. and {Rizzo}, J.~R. and {Ruggeri}, A.~C. and {Shabala}, S. and {Smeaton}, Z.~J. and {Trigilio}, C. and {Velovi{\'c}}, V.},
        title = "{MeerKAT reveals a ghostly thermal radio ring towards the Galactic Centre}",
      journal = {\aap},
         year = 2024,
        month = oct,
       volume = {690},
          eid = {A53},
        pages = {A53},
          doi = {10.1051/0004-6361/202450766},
archivePrefix = {arXiv},
       eprint = {2408.07727},
 primaryClass = {astro-ph.GA},
       adsurl = {https://ui.adsabs.harvard.edu/abs/2024A&A...690A..53B}
}

@ARTICLE{hop24,
       author = {{Hopkins}, Andrew and {Kapinska}, Anna and {Marvil}, Joshua and {Vernstrom}, Tessa and {Collier}, Jordan and {Norris}, Ray and {Gordon}, Yjan and {Duchesne}, Stefan and {Rudnick}, Lawrence and {Gupta}, Nikhel and {Carretti}, Ettore and {Anderson}, Craig and {Dai}, Shi and {G{\"u}rkan}, Gulay and {Parkinson}, David and {Prandoni}, Isabella and {Riggi}, Simone and {Shekhar Saraf}, Chandra and {Ma}, Yik Ki and {Filipovi{\'c}}, Miroslav D. and {Umana}, Grazia and {Bahr-Kalus}, Benedict and {Koribalski}, B{\"a}rbel Silvia and {Lenc}, Emil and {Ingallinera}, Adriano and {Afonso}, Jos{\'e} and {Ahmad}, Adeel and {Ahmed}, Ummee Tania and {Alexander}, Emma and {Andernach}, Heinz and {Asorey}, Jacobo and {Battisti}, Andrew J. and {Bilicki}, Maciej and {Botteon}, Andrea and {Brown}, Michael and {Br{\"u}ggen}, Marcus and {Cowley}, Michael and {Dage}, Kristen and {Hale}, Catherine Laura and {Hardcastle}, Martin and {Kothes}, Roland and {Lazarevi{\'c}}, Sanja and {Lin}, Yen-Ting and {Luken}, Kieran and {Moss}, Jeremy and {Prathap}, P.~K. Jahang and {ur Rahman}, Syed Faisal and {Reiprich}, Thomas and {Riseley}, Christopher and {Salvato}, Mara and {Seymour}, Nicholas and {Shabala}, Stanislav and {Smith}, Daniel and {Vaccari}, Mattia and {van Loon}, Jacco Th. and {Wong}, O. Ivy Ivy and {Zainal Alsaberi}, Rami and {Asher}, Albany and {Ball}, Brianna and {Barbosa}, Davi and {Biava}, Nadia and {Bradley}, Aaron and {Carvajal}, Rodrigo and {Crawford}, Evan J. and {Galvin}, Timothy James and {Huynh}, Minh and {Leahy}, Denis and {Matute}, Israel and {Moss}, Vanessa and {Pappalardo}, Ciro and {Smeaton}, Zachary and {Velovi{\'c}}, Velibor and {Zafar}, Tayyaba},
        title = "{The Evolutionary Map of the Universe: A new radio atlas for the southern hemisphere sky}",
      journal = {\pasa},
         year = 2025,
        month = may,
       volume = {42},
          eid = {e071},
        pages = {e071},
          doi = {10.1017/pasa.2025.10042},
archivePrefix = {arXiv},
       eprint = {2505.08271},
 primaryClass = {astro-ph.GA},
       adsurl = {https://ui.adsabs.harvard.edu/abs/2025PASA...42...71H}
}

@ARTICLE{goe24,
       author = {{Goedhart}, S. and {Cotton}, W.~D. and {Camilo}, F. and {Thompson}, M.~A. and {Umana}, G. and {Bietenholz}, M. and {Woudt}, P.~A. and {Anderson}, L.~D. and {Bordiu}, C. and {Buckley}, D.~A.~H. and {Buemi}, C.~S. and {Bufano}, F. and {Cavallaro}, F. and {Chen}, H. and {Chibueze}, J.~O. and {Egbo}, D. and {Frank}, B.~S. and {Hoare}, M.~G. and {Ingallinera}, A. and {Irabor}, T. and {Kraan-Korteweg}, R.~C. and {Kurapati}, S. and {Leto}, P. and {Loru}, S. and {Mutale}, M. and {Obonyo}, W.~O. and {Plavin}, A. and {Rajohnson}, S.~H.~A. and {Rigby}, A. and {Riggi}, S. and {Seidu}, M. and {Serra}, P. and {Smart}, B.~M. and {Stappers}, B.~W. and {Steyn}, N. and {Surnis}, M. and {Trigilio}, C. and {Williams}, G.~M. and {Abbott}, T.~D. and {Adam}, R.~M. and {Asad}, K.~M.~B. and {Baloyi}, T. and {Bauermeister}, E.~F. and {Bennet}, T.~G.~H. and {Bester}, H. and {Botha}, A.~G. and {Brederode}, L.~R.~S. and {Buchner}, S. and {Burger}, J.~P. and {Cheetham}, T. and {Cloete}, K. and {de Villiers}, M.~S. and {de Villiers}, D.~I.~L. and {du Toit}, L.~J. and {Esterhuyse}, S.~W.~P. and {Fanaroff}, B.~L. and {Fourie}, D.~J. and {Gamatham}, R.~R.~G. and {Gatsi}, T.~G. and {Geyer}, M. and {Gouws}, M. and {Gumede}, S.~C. and {Heywood}, I. and {Hokwana}, A. and {Hoosen}, S.~W. and {Horn}, D.~M. and {Horrell}, L.~M.~G. and {Hugo}, B.~V. and {Isaacson}, A.~I. and {J{\'o}zsa}, G.~I.~G. and {Jonas}, J.~L. and {Jordaan}, J.~D.~B.~L. and {Joubert}, A.~F. and {Julie}, R.~P.~M. and {Kapp}, F.~B. and {Kriek}, N. and {Kriel}, H. and {Krishnan}, V.~K. and {Kusel}, T.~W. and {Legodi}, L.~S. and {Lehmensiek}, R. and {Lord}, R.~T. and {Macfarlane}, P.~S. and {Magnus}, L.~G. and {Magozore}, C. and {Main}, J.~P.~L. and {Malan}, J.~A. and {Manley}, J.~R. and {Marais}, S.~J. and {Maree}, M.~D.~J. and {Martens}, A. and {Maruping}, P. and {McAlpine}, K. and {Merry}, B.~C. and {Mgodeli}, M. and {Millenaar}, R.~P. and {Mokone}, O.~J. and {Monama}, T.~E. and {New}, W.~S. and {Ngcebetsha}, B. and {Ngoasheng}, K.~J. and {Nicolson}, G.~D. and {Ockards}, M.~T. and {Oozeer}, N. and {Passmoor}, S.~S. and {Patel}, A.~A. and {Peens-Hough}, A. and {Perkins}, S.~J. and {Ramaila}, A.~J.~T. and {Ratcliffe}, S.~M. and {Renil}, R. and {Richter}, L.~L. and {Salie}, S. and {Sambu}, N. and {Schollar}, C.~T.~G. and {Schwardt}, L.~C. and {Schwartz}, R.~L. and {Serylak}, M. and {Siebrits}, R. and {Sirothia}, S.~K. and {Slabber}, M.~J. and {Smirnov}, O.~M. and {Tiplady}, A.~J. and {van Balla}, T.~J. and {van der Byl}, A. and {Van Tonder}, V. and {Venter}, A.~J. and {Venter}, M. and {Welz}, M.~G. and {Williams}, L.~P.},
        title = "{The SARAO MeerKAT 1.3 GHz Galactic Plane Survey}",
      journal = {\mnras},
         year = 2024,
        month = jun,
       volume = {531},
       number = {1},
        pages = {649-681},
          doi = {10.1093/mnras/stae1166},
archivePrefix = {arXiv},
       eprint = {2312.07275},
 primaryClass = {astro-ph.GA},
       adsurl = {https://ui.adsabs.harvard.edu/abs/2024MNRAS.531..649G}
}

@ARTICLE{hey22,
       author = {{Heywood}, I. and {Rammala}, I. and {Camilo}, F. and {Cotton}, W.~D. and {Yusef-Zadeh}, F. and {Abbott}, T.~D. and {Adam}, R.~M. and {Adams}, G. and {Aldera}, M.~A. and {Asad}, K.~M.~B. and {Bauermeister}, E.~F. and {Bennett}, T.~G.~H. and {Bester}, H.~L. and {Bode}, W.~A. and {Botha}, D.~H. and {Botha}, A.~G. and {Brederode}, L.~R.~S. and {Buchner}, S. and {Burger}, J.~P. and {Cheetham}, T. and {de Villiers}, D.~I.~L. and {Dikgale-Mahlakoana}, M.~A. and {du Toit}, L.~J. and {Esterhuyse}, S.~W.~P. and {Fanaroff}, B.~L. and {February}, S. and {Fourie}, D.~J. and {Frank}, B.~S. and {Gamatham}, R.~R.~G. and {Geyer}, M. and {Goedhart}, S. and {Gouws}, M. and {Gumede}, S.~C. and {Hlakola}, M.~J. and {Hokwana}, A. and {Hoosen}, S.~W. and {Horrell}, J.~M.~G. and {Hugo}, B. and {Isaacson}, A.~I. and {J{\'o}zsa}, G.~I.~G. and {Jonas}, J.~L. and {Joubert}, A.~F. and {Julie}, R.~P.~M. and {Kapp}, F.~B. and {Kenyon}, J.~S. and {Kotz{\'e}}, P.~P.~A. and {Kriek}, N. and {Kriel}, H. and {Krishnan}, V.~K. and {Lehmensiek}, R. and {Liebenberg}, D. and {Lord}, R.~T. and {Lunsky}, B.~M. and {Madisa}, K. and {Magnus}, L.~G. and {Mahgoub}, O. and {Makhaba}, A. and {Makhathini}, S. and {Malan}, J.~A. and {Manley}, J.~R. and {Marais}, S.~J. and {Martens}, A. and {Mauch}, T. and {Merry}, B.~C. and {Millenaar}, R.~P. and {Mnyandu}, N. and {Mokone}, O.~J. and {Monama}, T.~E. and {Mphego}, M.~C. and {New}, W.~S. and {Ngcebetsha}, B. and {Ngoasheng}, K.~J. and {Ockards}, M.~T. and {Oozeer}, N. and {Otto}, A.~J. and {Passmoor}, S.~S. and {Patel}, A.~A. and {Peens-Hough}, A. and {Perkins}, S.~J. and {Ramaila}, A.~J.~T. and {Ramanujam}, N.~M.~R. and {Ramudzuli}, Z.~R. and {Ratcliffe}, S.~M. and {Robyntjies}, A. and {Salie}, S. and {Sambu}, N. and {Schollar}, C.~T.~G. and {Schwardt}, L.~C. and {Schwartz}, R.~L. and {Serylak}, M. and {Siebrits}, R. and {Sirothia}, S.~K. and {Slabber}, M. and {Smirnov}, O.~M. and {Sofeya}, L. and {Taljaard}, B. and {Tasse}, C. and {Tiplady}, A.~J. and {Toruvanda}, O. and {Twum}, S.~N. and {van Balla}, T.~J. and {van der Byl}, A. and {van der Merwe}, C. and {Van Tonder}, V. and {Van Wyk}, R. and {Venter}, A.~J. and {Venter}, M. and {Wallace}, B.~H. and {Welz}, M.~G. and {Williams}, L.~P. and {Xaia}, B.},
        title = "{The 1.28 GHz MeerKAT Galactic Center Mosaic}",
      journal = {\apj},
         year = 2022,
        month = feb,
       volume = {925},
       number = {2},
          eid = {165},
        pages = {165},
          doi = {10.3847/1538-4357/ac449a},
archivePrefix = {arXiv},
       eprint = {2201.10541},
 primaryClass = {astro-ph.GA},
       adsurl = {https://ui.adsabs.harvard.edu/abs/2022ApJ...925..165H}
}

@ARTICLE{nor21b,
       author = {{Norris}, Ray P. and {Crawford}, Evan and {Macgregor}, Peter},
        title = "{Odd Radio Circles and Their Environment}",
      journal = {Galaxies},
         year = 2021,
        month = oct,
       volume = {9},
       number = {4},
          eid = {83},
        pages = {83},
          doi = {10.3390/galaxies9040083},
archivePrefix = {arXiv},
       eprint = {2111.01269},
 primaryClass = {astro-ph.GA},
       adsurl = {https://ui.adsabs.harvard.edu/abs/2021Galax...9...83N}
}

@ARTICLE{nor21a,
       author = {{Norris}, Ray P. and {Intema}, Huib T. and {Kapi{\'n}ska}, Anna D. and {Koribalski}, B{\"a}rbel S. and {Lenc}, Emil and {Rudnick}, L. and {Alsaberi}, Rami Z.~E. and {Anderson}, Craig and {Anderson}, G.~E. and {Crawford}, E. and {Crocker}, Roland and {English}, Jayanne and {Filipovi{\'c}}, Miroslav D. and {Galvin}, Tim J. and {Hopkins}, Andrew M. and {Hurley-Walker}, Natasha and {Inoue}, Susumu and {Luken}, Kieran and {Macgregor}, Peter J. and {Manojlovi{\'c}}, Pero and {Marvil}, Josh and {O'Brien}, Andrew N. and {Park}, Laurence and {Raja}, Wasim and {Shobhana}, Devika and {Venturi}, Tiziana and {Collier}, Jordan D. and {Hale}, Catherine and {Hotan}, Aidan and {Moss}, Vanessa and {Whiting}, Matthew},
        title = "{Unexpected circular radio objects at high Galactic latitude}",
      journal = {\pasa},
         year = 2021,
        month = jan,
       volume = {38},
          eid = {e003},
        pages = {e003},
          doi = {10.1017/pasa.2020.52},
archivePrefix = {arXiv},
       eprint = {2006.14805},
 primaryClass = {astro-ph.GA},
       adsurl = {https://ui.adsabs.harvard.edu/abs/2021PASA...38....3N}
}

@ARTICLE{kum24,
       author = {{Kumari}, Shobha and {Pal}, Sabyasachi},
        title = "{Discovery of a circularly symmetric extended diffuse radio emission around an elliptical galaxy with the VLA FIRST survey}",
      journal = {\mnras},
         year = 2024,
        month = feb,
       volume = {527},
       number = {4},
        pages = {11233-11239},
          doi = {10.1093/mnras/stad3953},
archivePrefix = {arXiv},
       eprint = {2401.01278},
 primaryClass = {astro-ph.GA},
       adsurl = {https://ui.adsabs.harvard.edu/abs/2024MNRAS.52711233K}
}

@ARTICLE{sme25,
       author = {{Smeaton}, Zachary J. and {Filipovi{\'c}}, Miroslav D. and {Koribalski}, B{\"a}rbel S. and {Sasaki}, Manami and {Alsaberi}, Rami Z.~E. and {Bradley}, Aaron C. and {Crawford}, Evan J. and {Dai}, Shi and {Gupta}, Nikhel and {Haberl}, Frank and {Hopkins}, Andrew M. and {Jarrett}, Thomas H. and {Lazarevi{\'c}}, Sanja and {Leahy}, Denis and {Macgregor}, Peter and {Rowell}, Gavin and {Shabala}, Stanislav S. and {Uro{\v{s}}evi{\'c}}, Dejan and {van Loon}, Jacco Th. and {Vernstrom}, Tessa},
        title = "{Stingrays in the radio sky: Two unusual diffuse radio relic sources in the direction of the Magellanic Stream}",
      journal = {\pasa},
         year = 2025,
        month = sep,
       volume = {42},
          eid = {e119},
        pages = {e119},
          doi = {10.1017/pasa.2025.10084},
archivePrefix = {arXiv},
       eprint = {2508.09495},
 primaryClass = {astro-ph.GA},
       adsurl = {https://ui.adsabs.harvard.edu/abs/2025PASA...42..119S}
}

@ARTICLE{kor24,
       author = {{Koribalski}, B{\"a}rbel S. and {Veronica}, Angie and {Dolag}, Klaus and {Reiprich}, Thomas H. and {Br{\"u}ggen}, Marcus and {Heywood}, Ian and {Andernach}, Heinz and {Dettmar}, Ralf-J{\"u}rgen and {Hoeft}, Matthias and {Zhang}, Xiaoyuan and {Bulbul}, Esra and {Garrel}, Christian and {J{\'o}zsa}, Gyula I.~G. and {English}, Jayanne},
        title = "{MeerKAT discovery of a double radio relic and odd radio circle: connecting cluster and galaxy merger shocks}",
      journal = {\mnras},
         year = 2024,
        month = jul,
       volume = {531},
       number = {3},
        pages = {3357-3372},
          doi = {10.1093/mnras/stae1254},
archivePrefix = {arXiv},
       eprint = {2304.11784},
 primaryClass = {astro-ph.GA},
       adsurl = {https://ui.adsabs.harvard.edu/abs/2024MNRAS.531.3357K}
}

@ARTICLE{fil22,
       author = {{Filipovi{\'c}}, Miroslav D. and {Payne}, J.~L. and {Alsaberi}, R.~Z.~E. and {Norris}, R.~P. and {Macgregor}, P.~J. and {Rudnick}, L. and {Koribalski}, B.~S. and {Leahy}, D. and {Ducci}, L. and {Kothes}, R. and {Andernach}, H. and {Barnes}, L. and {Boji{\v{c}}i{\'c}}, I.~S. and {Bozzetto}, L.~M. and {Brose}, R. and {Collier}, J.~D. and {Crawford}, E.~J. and {Crocker}, R.~M. and {Dai}, S. and {Galvin}, T.~J. and {Haberl}, F. and {Heber}, U. and {Hill}, T. and {Hopkins}, A.~M. and {Hurley-Walker}, N. and {Ingallinera}, A. and {Jarrett}, T. and {Kavanagh}, P.~J. and {Lenc}, E. and {Luken}, K.~J. and {Mackey}, D. and {Manojlovi{\'c}}, P. and {Maggi}, P. and {Maitra}, C. and {Pennock}, C.~M. and {Points}, S. and {Riggi}, S. and {Rowell}, G. and {Safi-Harb}, S. and {Sano}, H. and {Sasaki}, M. and {Shabala}, S. and {Stevens}, J. and {van Loon}, J. Th and {Tothill}, N.~F.~H. and {Umana}, G. and {Uro{\v{s}}evi{\'c}}, D. and {Velovi{\'c}}, V. and {Vernstrom}, T. and {West}, J.~L. and {Wan}, Z.},
        title = "{Mysterious odd radio circle near the large magellanic cloud - an intergalactic supernova remnant?}",
      journal = {\mnras},
         year = 2022,
        month = may,
       volume = {512},
       number = {1},
        pages = {265-284},
          doi = {10.1093/mnras/stac210},
archivePrefix = {arXiv},
       eprint = {2201.10026},
 primaryClass = {astro-ph.HE},
       adsurl = {https://ui.adsabs.harvard.edu/abs/2022MNRAS.512..265F}
}

@ARTICLE{kenyon2025,
       author = {{Kenyon}, J.~S. and {Perkins}, S.~J. and {Bester}, H.~L. and {Smirnov}, O.~M. and {Russeeawon}, C. and {Hugo}, B.~V.},
        title = "{Africanus II. QuartiCal: Calibrating radio interferometer data at scale using Numba and Dask}",
      journal = {Astronomy and Computing},
         year = 2025,
        month = jul,
       volume = {52},
          eid = {100962},
        pages = {100962},
          doi = {10.1016/j.ascom.2025.100962},
archivePrefix = {arXiv},
       eprint = {2412.10072},
 primaryClass = {astro-ph.IM},
       adsurl = {https://ui.adsabs.harvard.edu/abs/2025A&C....5200962K}
}

@INPROCEEDINGS{hugo2022,
       author = {{Hugo}, Benjamin V. and {Perkins}, S. and {Merry}, B. and {Mauch}, T. and {Smirnov}, O.~M.},
        title = "{Tricolour: An Optimized SumThreshold Flagger for MeerKAT}",
    booktitle = {Astronomical Data Analysis Software and Systems XXX},
         year = 2022,
       editor = {{Ruiz}, Jose Enrique and {Pierfedereci}, Francesco and {Teuben}, Peter},
       series = {Astronomical Society of the Pacific Conference Series},
       volume = {532},
        month = jul,
        pages = {541},
          doi = {10.48550/arXiv.2206.09179},
archivePrefix = {arXiv},
       eprint = {2206.09179},
 primaryClass = {astro-ph.IM},
       adsurl = {https://ui.adsabs.harvard.edu/abs/2022ASPC..532..541H}
}

@ARTICLE{laz24,
       author = {{Lazarevi{\'c}}, Sanja and {Filipovi{\'c}}, Miroslav D. and {Dai}, Shi and {Kothes}, Roland and {Ahmad}, Adeel and {Alsaberi}, Rami Z.~E. and {Balzan}, Joel C.~F. and {Barnes}, Luke A. and {Cotton}, William D. and {Edwards}, Philip G. and {Gordon}, Yjan A. and {Haberl}, Frank and {Hopkins}, Andrew M. and {Koribalski}, B{\"a}rbel S. and {Leahy}, Denis and {Maitra}, Chandreyee and {Mi{\'c}i{\'c}}, Marko and {Rowell}, Gavin and {Sasaki}, Manami and {Tothill}, Nicholas F.~H. and {Umana}, Grazia and {Velovi{\'c}}, Velibor},
        title = "{Fast as Potoroo: Radio continuum detection of a bow-shock pulsar wind nebula powered by pulsar J1638-4713}",
      journal = {\pasa},
         year = 2024,
        month = may,
       volume = {41},
          eid = {e032},
        pages = {e032},
          doi = {10.1017/pasa.2024.13},
archivePrefix = {arXiv},
       eprint = {2312.06961},
 primaryClass = {astro-ph.HE},
       adsurl = {https://ui.adsabs.harvard.edu/abs/2024PASA...41...32L}
}

@software{joz20,
       author = {{J{\'o}zsa}, Gyula I.~G. and {White}, Sarah V. and {Thorat}, Kshitij and {Smirnov}, Oleg M. and {Serra}, Paolo and {Ramatsoku}, Mpati and {Ramaila}, Athanaseus J.~T. and {Perkins}, Simon J. and {Moln{\'a}r}, D{\'a}niel Cs. and {Makhathini}, Sphesihle and {Maccagni}, Filippo M. and {Kleiner}, Dane and {Kamphuis}, Peter and {Hugo}, Benjamin V. and {de Blok}, W.~J.~G. and {Andati}, Lexy A.~L.},
        title = "{CARACal: Containerized Automated Radio Astronomy Calibration pipeline}",
 howpublished = {Astrophysics Source Code Library, record ascl:2006.014},
         year = 2020,
        month = jun,
          eid = {ascl:2006.014},
archivePrefix = {ascl},
       eprint = {2006.014},
       adsurl = {https://ui.adsabs.harvard.edu/abs/2020ascl.soft06014J}
}

@MISC{askapsoft,
       author = {{Guzman}, Juan and {Whiting}, Matthew and {Voronkov}, Max and
         {Mitchell}, Daniel and {Ord}, Stephen and {Collins}, Daniel and
         {Marquarding}, Malte and {Lahur}, Paulus and {Maher}, Tony and
         {Van Diepen}, Ger and {Bannister}, Keith and {Wu}, Xinyu and
         {Lenc}, Emil and {Khoo}, Jonathan and {Bastholm}, Eric},
        title = "{ASKAPsoft: ASKAP science data processor software}",
         year = 2019,
        month = dec,
          eid = {ascl:1912.003},
        pages = {ascl:1912.003},
archivePrefix = {ascl},
       eprint = {1912.003},
       adsurl = {https://ui.adsabs.harvard.edu/abs/2019ascl.soft12003G}
}

@ARTICLE{Norris25,
       author = {{Norris}, Ray P. and {Koribalski}, B{\"a}rbel S. and {Hale}, Catherine L. and {Jarvis}, Matt J. and {Macgregor}, Peter J. and {Taylor}, A. Russell},
        title = "{MeerKAT discovery of a MIGHTEE Odd Radio Circle}",
      journal = {\mnras},
         year = 2025,
        month = feb,
       volume = {537},
       number = {1},
        pages = {L42-L48},
          doi = {10.1093/mnrasl/slae114},
archivePrefix = {arXiv},
       eprint = {2411.17311},
 primaryClass = {astro-ph.GA},
       adsurl = {https://ui.adsabs.harvard.edu/abs/2025MNRAS.537L..42N}
}

@ARTICLE{norris2022,
       author = {{Norris}, Ray P. and {Collier}, J.~D. and {Crocker}, Roland M. and {Heywood}, Ian and {Macgregor}, Peter and {Rudnick}, L. and {Shabala}, Stas and {Andernach}, Heinz and {da Cunha}, Elisabete and {English}, Jayanne and {Filipovi{\'c}}, Miroslav and {Koribalski}, B{\"a}rbel S. and {Luken}, Kieran and {Robotham}, Aaron and {Sekhar}, Srikrishna and {Thorne}, Jessica E. and {Vernstrom}, Tessa},
        title = "{MeerKAT uncovers the physics of an odd radio circle}",
      journal = {\mnras},
         year = 2022,
        month = jun,
       volume = {513},
       number = {1},
        pages = {1300-1316},
          doi = {10.1093/mnras/stac701},
archivePrefix = {arXiv},
       eprint = {2203.10669},
 primaryClass = {astro-ph.GA},
       adsurl = {https://ui.adsabs.harvard.edu/abs/2022MNRAS.513.1300N}
}

@ARTICLE{offringa2023,
       author = {{Offringa}, A.~R. and {Adebahr}, B. and {Kutkin}, A. and {Adams}, E.~A.~K. and {Oosterloo}, T.~A. and {van der Hulst}, J.~M. and {D{\'e}nes}, H. and {Bassa}, C.~G. and {Lucero}, D.~L. and {Blok}, W.~J.~G. and {Hess}, K.~M. and {van Leeuwen}, J. and {Loose}, G.~M. and {Maan}, Y. and {Oostrum}, L.~C. and {Orr{\'u}}, E. and {Vohl}, D. and {Ziemke}, J.},
        title = "{An interference detection strategy for Apertif based on AOFlagger 3}",
      journal = {\aap},
         year = 2023,
        month = feb,
       volume = {670},
          eid = {A166},
        pages = {A166},
          doi = {10.1051/0004-6361/202245022},
archivePrefix = {arXiv},
       eprint = {2301.01562},
 primaryClass = {astro-ph.IM},
       adsurl = {https://ui.adsabs.harvard.edu/abs/2023A&A...670A.166O}
}

@dataset{2MASS_catalogue,
       author = {{Cutri}, R.~M. and {Skrutskie}, M.~F. and {van Dyk}, S. and {Beichman}, C.~A. and {Carpenter}, J.~M. and {Chester}, T. and {Cambresy}, L. and {Evans}, T. and {Fowler}, J. and {Gizis}, J. and {Howard}, E. and {Huchra}, J. and {Jarrett}, T. and {Kopan}, E.~L. and {Kirkpatrick}, J.~D. and {Light}, R.~M. and {Marsh}, K.~A. and {McCallon}, H. and {Schneider}, S. and {Stiening}, R. and {Sykes}, M. and {Weinberg}, M. and {Wheaton}, W.~A. and {Wheelock}, S. and {Zacarias}, N.},
        title = "{VizieR Online Data Catalog: 2MASS All-Sky Catalog of Point Sources (Cutri+ 2003)}",
 howpublished = {VizieR On-line Data Catalog: II/246.  Originally published in: University of Massachusetts and Infrared Processing and Analysis Center, (IPAC/California Institute of Technology) (2003)},
         year = 2003,
        month = jun,
          eid = {II/246},
       adsurl = {https://ui.adsabs.harvard.edu/abs/2003yCat.2246....0C}
}

@MISC{wise_catalogue,
       author = {{Cutri}, R.~M. and {Wright}, E.~L. and {Conrow}, T. and {Bauer}, J. and {Benford}, D. and {Brandenburg}, H. and {Dailey}, J. and {Eisenhardt}, P.~R.~M. and {Evans}, T. and {Fajardo-Acosta}, S. and {Fowler}, J. and {Gelino}, C. and {Grillmair}, C. and {Harbut}, M. and {Hoffman}, D. and {Jarrett}, T. and {Kirkpatrick}, J.~D. and {Leisawitz}, D. and {Liu}, W. and {Mainzer}, A. and {Marsh}, K. and {Masci}, F. and {McCallon}, H. and {Padgett}, D. and {Ressler}, M.~E. and {Royer}, D. and {Skrutskie}, M.~F. and {Stanford}, S.~A. and {Wyatt}, P.~L. and {Tholen}, D. and {Tsai}, C.~W. and {Wachter}, S. and {Wheelock}, S.~L. and {Yan}, L. and {Alles}, R. and {Beck}, R. and {Grav}, T. and {Masiero}, J. and {McCollum}, B. and {McGehee}, P. and {Papin}, M. and {Wittman}, M.},
        title = "{Explanatory Supplement to the WISE All-Sky Data Release Products}",
 howpublished = {Explanatory Supplement to the WISE All-Sky Data Release Products},
         year = 2012,
        month = mar,
        pages = {1},
       adsurl = {https://ui.adsabs.harvard.edu/abs/2012wise.rept....1C}
}

@ARTICLE{wise,
       author = {{Wright}, Edward L. and {Eisenhardt}, Peter R.~M. and {Mainzer}, Amy K. and {Ressler}, Michael E. and {Cutri}, Roc M. and {Jarrett}, Thomas and {Kirkpatrick}, J. Davy and {Padgett}, Deborah and {McMillan}, Robert S. and {Skrutskie}, Michael and {Stanford}, S.~A. and {Cohen}, Martin and {Walker}, Russell G. and {Mather}, John C. and {Leisawitz}, David and {Gautier}, Thomas N., III and {McLean}, Ian and {Benford}, Dominic and {Lonsdale}, Carol J. and {Blain}, Andrew and {Mendez}, Bryan and {Irace}, William R. and {Duval}, Valerie and {Liu}, Fengchuan and {Royer}, Don and {Heinrichsen}, Ingolf and {Howard}, Joan and {Shannon}, Mark and {Kendall}, Martha and {Walsh}, Amy L. and {Larsen}, Mark and {Cardon}, Joel G. and {Schick}, Scott and {Schwalm}, Mark and {Abid}, Mohamed and {Fabinsky}, Beth and {Naes}, Larry and {Tsai}, Chao-Wei},
        title = "{The Wide-field Infrared Survey Explorer (WISE): Mission Description and Initial On-orbit Performance}",
      journal = {\aj},
         year = 2010,
        month = dec,
       volume = {140},
       number = {6},
        pages = {1868-1881},
          doi = {10.1088/0004-6256/140/6/1868},
archivePrefix = {arXiv},
       eprint = {1008.0031},
 primaryClass = {astro-ph.IM},
       adsurl = {https://ui.adsabs.harvard.edu/abs/2010AJ....140.1868W}
}

@ARTICLE{SPIRE,
       author = {{Griffin}, M.~J. and {Abergel}, A. and {Abreu}, A. and {Ade}, P.~A.~R. and {Andr{\'e}}, P. and {Augueres}, J. -L. and {Babbedge}, T. and {Bae}, Y. and {Baillie}, T. and {Baluteau}, J. -P. and {Barlow}, M.~J. and {Bendo}, G. and {Benielli}, D. and {Bock}, J.~J. and {Bonhomme}, P. and {Brisbin}, D. and {Brockley-Blatt}, C. and {Caldwell}, M. and {Cara}, C. and {Castro-Rodriguez}, N. and {Cerulli}, R. and {Chanial}, P. and {Chen}, S. and {Clark}, E. and {Clements}, D.~L. and {Clerc}, L. and {Coker}, J. and {Communal}, D. and {Conversi}, L. and {Cox}, P. and {Crumb}, D. and {Cunningham}, C. and {Daly}, F. and {Davis}, G.~R. and {de Antoni}, P. and {Delderfield}, J. and {Devin}, N. and {di Giorgio}, A. and {Didschuns}, I. and {Dohlen}, K. and {Donati}, M. and {Dowell}, A. and {Dowell}, C.~D. and {Duband}, L. and {Dumaye}, L. and {Emery}, R.~J. and {Ferlet}, M. and {Ferrand}, D. and {Fontignie}, J. and {Fox}, M. and {Franceschini}, A. and {Frerking}, M. and {Fulton}, T. and {Garcia}, J. and {Gastaud}, R. and {Gear}, W.~K. and {Glenn}, J. and {Goizel}, A. and {Griffin}, D.~K. and {Grundy}, T. and {Guest}, S. and {Guillemet}, L. and {Hargrave}, P.~C. and {Harwit}, M. and {Hastings}, P. and {Hatziminaoglou}, E. and {Herman}, M. and {Hinde}, B. and {Hristov}, V. and {Huang}, M. and {Imhof}, P. and {Isaak}, K.~J. and {Israelsson}, U. and {Ivison}, R.~J. and {Jennings}, D. and {Kiernan}, B. and {King}, K.~J. and {Lange}, A.~E. and {Latter}, W. and {Laurent}, G. and {Laurent}, P. and {Leeks}, S.~J. and {Lellouch}, E. and {Levenson}, L. and {Li}, B. and {Li}, J. and {Lilienthal}, J. and {Lim}, T. and {Liu}, S.~J. and {Lu}, N. and {Madden}, S. and {Mainetti}, G. and {Marliani}, P. and {McKay}, D. and {Mercier}, K. and {Molinari}, S. and {Morris}, H. and {Moseley}, H. and {Mulder}, J. and {Mur}, M. and {Naylor}, D.~A. and {Nguyen}, H. and {O'Halloran}, B. and {Oliver}, S. and {Olofsson}, G. and {Olofsson}, H. -G. and {Orfei}, R. and {Page}, M.~J. and {Pain}, I. and {Panuzzo}, P. and {Papageorgiou}, A. and {Parks}, G. and {Parr-Burman}, P. and {Pearce}, A. and {Pearson}, C. and {P{\'e}rez-Fournon}, I. and {Pinsard}, F. and {Pisano}, G. and {Podosek}, J. and {Pohlen}, M. and {Polehampton}, E.~T. and {Pouliquen}, D. and {Rigopoulou}, D. and {Rizzo}, D. and {Roseboom}, I.~G. and {Roussel}, H. and {Rowan-Robinson}, M. and {Rownd}, B. and {Saraceno}, P. and {Sauvage}, M. and {Savage}, R. and {Savini}, G. and {Sawyer}, E. and {Scharmberg}, C. and {Schmitt}, D. and {Schneider}, N. and {Schulz}, B. and {Schwartz}, A. and {Shafer}, R. and {Shupe}, D.~L. and {Sibthorpe}, B. and {Sidher}, S. and {Smith}, A. and {Smith}, A.~J. and {Smith}, D. and {Spencer}, L. and {Stobie}, B. and {Sudiwala}, R. and {Sukhatme}, K. and {Surace}, C. and {Stevens}, J.~A. and {Swinyard}, B.~M. and {Trichas}, M. and {Tourette}, T. and {Triou}, H. and {Tseng}, S. and {Tucker}, C. and {Turner}, A. and {Vaccari}, M. and {Valtchanov}, I. and {Vigroux}, L. and {Virique}, E. and {Voellmer}, G. and {Walker}, H. and {Ward}, R. and {Waskett}, T. and {Weilert}, M. and {Wesson}, R. and {White}, G.~J. and {Whitehouse}, N. and {Wilson}, C.~D. and {Winter}, B. and {Woodcraft}, A.~L. and {Wright}, G.~S. and {Xu}, C.~K. and {Zavagno}, A. and {Zemcov}, M. and {Zhang}, L. and {Zonca}, E.},
        title = "{The Herschel-SPIRE instrument and its in-flight performance}",
      journal = {\aap},
         year = 2010,
        month = jul,
       volume = {518},
          eid = {L3},
        pages = {L3},
          doi = {10.1051/0004-6361/201014519},
archivePrefix = {arXiv},
       eprint = {1005.5123},
 primaryClass = {astro-ph.IM},
       adsurl = {https://ui.adsabs.harvard.edu/abs/2010A&A...518L...3G}
}

@ARTICLE{PACS,
       author = {{Poglitsch}, A. and {Waelkens}, C. and {Geis}, N. and {Feuchtgruber}, H. and {Vandenbussche}, B. and {Rodriguez}, L. and {Krause}, O. and {Renotte}, E. and {van Hoof}, C. and {Saraceno}, P. and {Cepa}, J. and {Kerschbaum}, F. and {Agn{\`e}se}, P. and {Ali}, B. and {Altieri}, B. and {Andreani}, P. and {Augueres}, J. -L. and {Balog}, Z. and {Barl}, L. and {Bauer}, O.~H. and {Belbachir}, N. and {Benedettini}, M. and {Billot}, N. and {Boulade}, O. and {Bischof}, H. and {Blommaert}, J. and {Callut}, E. and {Cara}, C. and {Cerulli}, R. and {Cesarsky}, D. and {Contursi}, A. and {Creten}, Y. and {De Meester}, W. and {Doublier}, V. and {Doumayrou}, E. and {Duband}, L. and {Exter}, K. and {Genzel}, R. and {Gillis}, J. -M. and {Gr{\"o}zinger}, U. and {Henning}, T. and {Herreros}, J. and {Huygen}, R. and {Inguscio}, M. and {Jakob}, G. and {Jamar}, C. and {Jean}, C. and {de Jong}, J. and {Katterloher}, R. and {Kiss}, C. and {Klaas}, U. and {Lemke}, D. and {Lutz}, D. and {Madden}, S. and {Marquet}, B. and {Martignac}, J. and {Mazy}, A. and {Merken}, P. and {Montfort}, F. and {Morbidelli}, L. and {M{\"u}ller}, T. and {Nielbock}, M. and {Okumura}, K. and {Orfei}, R. and {Ottensamer}, R. and {Pezzuto}, S. and {Popesso}, P. and {Putzeys}, J. and {Regibo}, S. and {Reveret}, V. and {Royer}, P. and {Sauvage}, M. and {Schreiber}, J. and {Stegmaier}, J. and {Schmitt}, D. and {Schubert}, J. and {Sturm}, E. and {Thiel}, M. and {Tofani}, G. and {Vavrek}, R. and {Wetzstein}, M. and {Wieprecht}, E. and {Wiezorrek}, E.},
        title = "{The Photodetector Array Camera and Spectrometer (PACS) on the Herschel Space Observatory}",
      journal = {\aap},
         year = 2010,
        month = jul,
       volume = {518},
          eid = {L2},
        pages = {L2},
          doi = {10.1051/0004-6361/201014535},
archivePrefix = {arXiv},
       eprint = {1005.1487},
 primaryClass = {astro-ph.IM},
       adsurl = {https://ui.adsabs.harvard.edu/abs/2010A&A...518L...2P}
}

@ARTICLE{HIGAL,
       author = {{Molinari}, S. and {Swinyard}, B. and {Bally}, J. and {Barlow}, M. and {Bernard}, J. -P. and {Martin}, P. and {Moore}, T. and {Noriega-Crespo}, A. and {Plume}, R. and {Testi}, L. and {Zavagno}, A. and {Abergel}, A. and {Ali}, B. and {Anderson}, L. and {Andr{\'e}}, P. and {Baluteau}, J. -P. and {Battersby}, C. and {Beltr{\'a}n}, M.~T. and {Benedettini}, M. and {Billot}, N. and {Blommaert}, J. and {Bontemps}, S. and {Boulanger}, F. and {Brand}, J. and {Brunt}, C. and {Burton}, M. and {Calzoletti}, L. and {Carey}, S. and {Caselli}, P. and {Cesaroni}, R. and {Cernicharo}, J. and {Chakrabarti}, S. and {Chrysostomou}, A. and {Cohen}, M. and {Compiegne}, M. and {de Bernardis}, P. and {de Gasperis}, G. and {di Giorgio}, A.~M. and {Elia}, D. and {Faustini}, F. and {Flagey}, N. and {Fukui}, Y. and {Fuller}, G.~A. and {Ganga}, K. and {Garcia-Lario}, P. and {Glenn}, J. and {Goldsmith}, P.~F. and {Griffin}, M. and {Hoare}, M. and {Huang}, M. and {Ikhenaode}, D. and {Joblin}, C. and {Joncas}, G. and {Juvela}, M. and {Kirk}, J.~M. and {Lagache}, G. and {Li}, J.~Z. and {Lim}, T.~L. and {Lord}, S.~D. and {Marengo}, M. and {Marshall}, D.~J. and {Masi}, S. and {Massi}, F. and {Matsuura}, M. and {Minier}, V. and {Miville-Desch{\^e}nes}, M. -A. and {Montier}, L.~A. and {Morgan}, L. and {Motte}, F. and {Mottram}, J.~C. and {M{\"u}ller}, T.~G. and {Natoli}, P. and {Neves}, J. and {Olmi}, L. and {Paladini}, R. and {Paradis}, D. and {Parsons}, H. and {Peretto}, N. and {Pestalozzi}, M. and {Pezzuto}, S. and {Piacentini}, F. and {Piazzo}, L. and {Polychroni}, D. and {Pomar{\`e}s}, M. and {Popescu}, C.~C. and {Reach}, W.~T. and {Ristorcelli}, I. and {Robitaille}, J. -F. and {Robitaille}, T. and {Rod{\'o}n}, J.~A. and {Roy}, A. and {Royer}, P. and {Russeil}, D. and {Saraceno}, P. and {Sauvage}, M. and {Schilke}, P. and {Schisano}, E. and {Schneider}, N. and {Schuller}, F. and {Schulz}, B. and {Sibthorpe}, B. and {Smith}, H.~A. and {Smith}, M.~D. and {Spinoglio}, L. and {Stamatellos}, D. and {Strafella}, F. and {Stringfellow}, G.~S. and {Sturm}, E. and {Taylor}, R. and {Thompson}, M.~A. and {Traficante}, A. and {Tuffs}, R.~J. and {Umana}, G. and {Valenziano}, L. and {Vavrek}, R. and {Veneziani}, M. and {Viti}, S. and {Waelkens}, C. and {Ward-Thompson}, D. and {White}, G. and {Wilcock}, L.~A. and {Wyrowski}, F. and {Yorke}, H.~W. and {Zhang}, Q.},
        title = "{Clouds, filaments, and protostars: The Herschel Hi-GAL Milky Way}",
      journal = {\aap},
         year = 2010,
        month = jul,
       volume = {518},
          eid = {L100},
        pages = {L100},
          doi = {10.1051/0004-6361/201014659},
archivePrefix = {arXiv},
       eprint = {1005.3317},
 primaryClass = {astro-ph.GA},
       adsurl = {https://ui.adsabs.harvard.edu/abs/2010A&A...518L.100M}
}

@ARTICLE{Camilloni,
       author = {{Camilloni}, Francesco and {Becker}, Werner and {Predehl}, Peter and {Dennerl}, Konrad and {Freyberg}, Michael and {Mayer}, Martin G.~F. and {Sasaki}, Manami},
        title = "{SRG/eROSITA and XMM-Newton observations of Vela Jr}",
      journal = {\aap},
         year = 2023,
        month = may,
       volume = {673},
          eid = {A45},
        pages = {A45},
          doi = {10.1051/0004-6361/202245475},
archivePrefix = {arXiv},
       eprint = {2303.12686},
 primaryClass = {astro-ph.HE},
       adsurl = {https://ui.adsabs.harvard.edu/abs/2023A&A...673A..45C}
}

@ARTICLE{Schlafly11,
       author = {{Schlafly}, Edward F. and {Finkbeiner}, Douglas P.},
        title = "{Measuring Reddening with Sloan Digital Sky Survey Stellar Spectra and Recalibrating SFD}",
      journal = {\apj},
         year = 2011,
        month = aug,
       volume = {737},
       number = {2},
          eid = {103},
        pages = {103},
          doi = {10.1088/0004-637X/737/2/103},
archivePrefix = {arXiv},
       eprint = {1012.4804},
 primaryClass = {astro-ph.GA},
       adsurl = {https://ui.adsabs.harvard.edu/abs/2011ApJ...737..103S}
}

@ARTICLE{Cappa2002,
       author = {{Cappa}, C.~E. and {Goss}, W.~M. and {Pineault}, S.},
        title = "{VLA Radio Continuum and IRAS Observations of the Ring Nebulae around WR 101 and WR 113}",
      journal = {\aj},
         year = 2002,
        month = jun,
       volume = {123},
       number = {6},
        pages = {3348-3355},
          doi = {10.1086/340725},
       adsurl = {https://ui.adsabs.harvard.edu/abs/2002AJ....123.3348C}
}

@ARTICLE{Umana2005,
       author = {{Umana}, G. and {Buemi}, C.~S. and {Trigilio}, C. and {Leto}, P.},
        title = "{Current day mass loss rate for Luminous Blue Variable IRAS 18576+0341}",
      journal = {\aap},
         year = 2005,
        month = jul,
       volume = {437},
       number = {1},
        pages = {L1-L5},
          doi = {10.1051/0004-6361:200500126},
       adsurl = {https://ui.adsabs.harvard.edu/abs/2005A&A...437L...1U}
}

@ARTICLE{Duncan,
       author = {{Duncan}, R.~A. and {White}, S.~M.},
        title = "{Radio images of four luminous blue variable stars}",
      journal = {\mnras},
         year = 2002,
        month = feb,
       volume = {330},
       number = {1},
        pages = {63-68},
          doi = {10.1046/j.1365-8711.2002.05034.x},
       adsurl = {https://ui.adsabs.harvard.edu/abs/2002MNRAS.330...63D}
}

@ARTICLE{Dougherty_WR,
       author = {{Dougherty}, S.~M. and {Williams}, P.~M.},
        title = "{Non-thermal emission in Wolf-Rayet stars: are massive companions required?}",
      journal = {\mnras},
         year = 2000,
        month = dec,
       volume = {319},
       number = {4},
        pages = {1005-1010},
          doi = {10.1046/j.1365-8711.2000.03837.x},
       adsurl = {https://ui.adsabs.harvard.edu/abs/2000MNRAS.319.1005D}
}

@ARTICLE{Prajapati2019,
       author = {{Prajapati}, Prachi and {Tej}, Anandmayee and {del Palacio}, Santiago and {Benaglia}, Paula and {CH}, Ishwara-Chandra and {Vig}, Sarita and {Mandal}, Samir and {Kanti Ghosh}, Swarna},
        title = "{Investigating Particle Acceleration in the Wolf-Rayet Bubble G2.4+1.4}",
      journal = {\apjl},
         year = 2019,
        month = oct,
       volume = {884},
       number = {2},
          eid = {L49},
        pages = {L49},
          doi = {10.3847/2041-8213/ab4992},
archivePrefix = {arXiv},
       eprint = {1909.12332},
 primaryClass = {astro-ph.HE},
       adsurl = {https://ui.adsabs.harvard.edu/abs/2019ApJ...884L..49P}
}

@ARTICLE{Churchwell2009,
       author = {{Churchwell}, Ed and {Babler}, Brian L. and {Meade}, Marilyn R. and {Whitney}, Barbara A. and {Benjamin}, Robert and {Indebetouw}, Remy and {Cyganowski}, Claudia and {Robitaille}, Thomas P. and {Povich}, Matthew and {Watson}, Christer and {Bracker}, Steve},
        title = "{The Spitzer/GLIMPSE Surveys: A New View of the Milky Way}",
      journal = {\pasp},
         year = 2009,
        month = mar,
       volume = {121},
       number = {877},
        pages = {213},
          doi = {10.1086/597811},
       adsurl = {https://ui.adsabs.harvard.edu/abs/2009PASP..121..213C}
}

@ARTICLE{Urosevic2022,
       author = {{Uro{\v{s}}evi{\'c}}, Dejan},
        title = "{On the Determination of the Evolutionary Status of Supernova Remnants from Radio Observation Data}",
      journal = {\pasp},
         year = 2022,
        month = jun,
       volume = {134},
       number = {1036},
          eid = {061001},
        pages = {061001},
          doi = {10.1088/1538-3873/ac6e4c},
archivePrefix = {arXiv},
       eprint = {2205.04223},
 primaryClass = {astro-ph.HE},
       adsurl = {https://ui.adsabs.harvard.edu/abs/2022PASP..134f1001U}
}

@ARTICLE{Reynolds2012,
       author = {{Reynolds}, Stephen P. and {Gaensler}, B.~M. and {Bocchino}, Fabrizio},
        title = "{Magnetic Fields in Supernova Remnants and Pulsar-Wind Nebulae}",
      journal = {\ssr},
         year = 2012,
        month = may,
       volume = {166},
       number = {1-4},
        pages = {231-261},
          doi = {10.1007/s11214-011-9775-y},
archivePrefix = {arXiv},
       eprint = {1104.4047},
 primaryClass = {astro-ph.GA},
       adsurl = {https://ui.adsabs.harvard.edu/abs/2012SSRv..166..231R}
}

@ARTICLE{Torne2015,
       author = {{Torne}, P. and {Eatough}, R.~P. and {Karuppusamy}, R. and {Kramer}, M. and {Paubert}, G. and {Klein}, B. and {Desvignes}, G. and {Champion}, D.~J. and {Wiesemeyer}, H. and {Kramer}, C. and {Spitler}, L.~G. and {Thum}, C. and {Gusten}, R. and {Schuster}, K.~F. and {Cognard}, I.},
        title = "{Simultaneous multifrequency radio observations of the Galactic Centre magnetar SGR J1745-2900.}",
      journal = {\mnras},
         year = 2015,
        month = jul,
       volume = {451},
        pages = {L50-L54},
          doi = {10.1093/mnrasl/slv063},
archivePrefix = {arXiv},
       eprint = {1504.07241},
 primaryClass = {astro-ph.HE},
       adsurl = {https://ui.adsabs.harvard.edu/abs/2015MNRAS.451L..50T}
}

@ARTICLE{Anderson2025,
       author = {{Anderson}, L.~D. and {Camilo}, F. and {Faerber}, T. and {Bietenholz}, M. and {Bordiu}, C. and {Bufano}, F. and {Chibueze}, J.~O. and {Cotton}, W.~D. and {Ingallinera}, A. and {Loru}, S. and {Rigby}, A. and {Riggi}, S. and {Thompson}, M.~A. and {Trigilio}, C. and {Umana}, G. and {Williams}, G.~M.},
        title = "{Supernova remnant candidates discovered by the SARAO MeerKAT Galactic Plane Survey}",
      journal = {\aap},
         year = 2025,
        month = jan,
       volume = {693},
          eid = {A247},
        pages = {A247},
          doi = {10.1051/0004-6361/202451038},
archivePrefix = {arXiv},
       eprint = {2409.16607},
 primaryClass = {astro-ph.GA},
       adsurl = {https://ui.adsabs.harvard.edu/abs/2025A&A...693A.247A}
}

@ARTICLE{Kuhn2021,
       author = {{Kuhn}, Michael A. and {de Souza}, Rafael S. and {Krone-Martins}, Alberto and {Castro-Ginard}, Alfred and {Ishida}, Emille E.~O. and {Povich}, Matthew S. and {Hillenbrand}, Lynne A. and {COIN Collaboration}},
        title = "{SPICY: The Spitzer/IRAC Candidate YSO Catalog for the Inner Galactic Midplane}",
      journal = {\apjs},
         year = 2021,
        month = jun,
       volume = {254},
       number = {2},
          eid = {33},
        pages = {33},
          doi = {10.3847/1538-4365/abe465},
archivePrefix = {arXiv},
       eprint = {2011.12961},
 primaryClass = {astro-ph.GA},
       adsurl = {https://ui.adsabs.harvard.edu/abs/2021ApJS..254...33K}
}

@ARTICLE{degasperin2026,
       author = {{De Gasperin}, F. and {Br{\"u}ggen}, M. and {Pasini}, T. and {Andernach}, H. and {Ivleva}, A. and {Spingola}, C. and {B{\"o}ss}, L.~M. and {Callingham}, J. and {Hardcastle}, M. and {Di Gennaro}, G.},
        title = "{Single- and double-headed odd radio circles in the LOFAR surveys}",
      journal = {\aap},
         year = 2026,
        month = may,
       volume = {709},
          eid = {A154},
        pages = {A154},
          doi = {10.1051/0004-6361/202658988},
archivePrefix = {arXiv},
       eprint = {2602.18294},
 primaryClass = {astro-ph.GA},
       adsurl = {https://scixplorer.org/abs/2026A&A...709A.154D}
}

@ARTICLE{riguccini2019,
       author = {{Riguccini}, Laurie A. and {Treister}, Ezequiel and {Men{\'e}ndez-Delmestre}, Karin and {Cardamone}, Carolin and {Civano}, Francesca and {Gon{\c{c}}alves}, Thiago S. and {Hasinger}, Guenther and {Koekemoer}, Anton M. and {Lanzuisi}, Giorgio and {Le Floc'h}, Emeric and {Lusso}, Elisabeta and {Lutz}, Dieter and {Marchesi}, Stefano and {Miyaji}, Takamitsu and {Pozzi}, Francesca and {Ricci}, Claudio and {Rodighiero}, Giulia and {Salvato}, Mara and {Sanders}, Dave and {Schawinski}, Kevin and {Suh}, Hyewon},
        title = "{The Composite Nature of Dust-obscured Galaxies (DOGs) at z {\ensuremath{\sim}} 2-3 in the COSMOS Field. II. The AGN Fraction}",
      journal = {\aj},
         year = 2019,
        month = jun,
       volume = {157},
       number = {6},
          eid = {233},
        pages = {233},
          doi = {10.3847/1538-3881/ab16cd},
archivePrefix = {arXiv},
       eprint = {1904.04263},
 primaryClass = {astro-ph.GA},
       adsurl = {https://ui.adsabs.harvard.edu/abs/2019AJ....157..233R}
}

@ARTICLE{Dolag2023,
       author = {{Dolag}, Klaus and {B{\"o}ss}, Ludwig M. and {Koribalski}, B{\"a}rbel S. and {Steinwandel}, Ulrich P. and {Valentini}, Milena},
        title = "{Insights on the Origin of Odd Radio Circles from Cosmological Simulations}",
      journal = {\apj},
         year = 2023,
        month = mar,
       volume = {945},
       number = {1},
          eid = {74},
        pages = {74},
          doi = {10.3847/1538-4357/acb5f5},
archivePrefix = {arXiv},
       eprint = {2208.15003},
 primaryClass = {astro-ph.GA},
       adsurl = {https://ui.adsabs.harvard.edu/abs/2023ApJ...945...74D}
}

@ARTICLE{Shabala2024,
       author = {{Shabala}, S.~S. and {Yates-Jones}, P.~M. and {Jerrim}, L.~A. and {Turner}, R.~J. and {Krause}, M.~G.~H. and {Norris}, R.~P. and {Koribalski}, B.~S. and {Filipovi{\'c}}, M. and {Rudnick}, L. and {Power}, C. and {Crocker}, R.~M.},
        title = "{Are Odd Radio Circles phoenixes of powerful radio galaxies?}",
      journal = {\pasa},
         year = 2024,
        month = jan,
       volume = {41},
          eid = {e024},
        pages = {e024},
          doi = {10.1017/pasa.2024.11},
archivePrefix = {arXiv},
       eprint = {2402.09708},
 primaryClass = {astro-ph.GA},
       adsurl = {https://ui.adsabs.harvard.edu/abs/2024PASA...41...24S}
}

@ARTICLE{Coil2024,
       author = {{Coil}, Alison L. and {Perrotta}, Serena and {Rupke}, David S.~N. and {Lochhaas}, Cassandra and {Tremonti}, Christy A. and {Diamond-Stanic}, Aleks and {Fielding}, Drummond and {Geach}, James E. and {Hickox}, Ryan C. and {Moustakas}, John and {Rudnick}, Gregory H. and {Sell}, Paul and {Whalen}, Kelly E.},
        title = "{Ionized gas extends over 40 kpc in an odd radio circle host galaxy}",
      journal = {\nat},
         year = 2024,
        month = jan,
       volume = {625},
       number = {7995},
        pages = {459-462},
          doi = {10.1038/s41586-023-06752-8},
archivePrefix = {arXiv},
       eprint = {2310.15162},
 primaryClass = {astro-ph.GA},
       adsurl = {https://ui.adsabs.harvard.edu/abs/2024Natur.625..459C}
}

@ARTICLE{fil25,
       author = {{Filipovi{\'c}}, Miroslav D. and {Smeaton}, Zachary J. and {Kothes}, Roland and {Mantovanini}, Silvia and {Kosti{\'c}}, Petar and {Leahy}, Denis and {Ahmad}, Adeel and {Anderson}, Gemma and {Araya}, Miguel and {Ball}, Brianna D. and {Becker}, Werner and {Bordiu}, Cristobal and {Bradley}, Aaron C. and {Brose}, Robert and {Burger-Scheidlin}, Christopher and {Dai}, Shi and {Duchesne}, Stefan and {Galvin}, Timothy J. and {Hopkins}, Andrew M. and {Hurley-Walker}, Natasha and {Koribalski}, B{\"a}rbel S. and {Lazarevi{\'c}}, Sanja and {Lundqvist}, Peter and {Mackey}, Jonathan and {Martin}, Pierrick and {McGee}, Padric and {Mitra{\v{s}}inovi{\'c}}, Ana and {Payne}, Jeffrey L. and {Riggi}, Simone and {Ross}, Kathryn and {Rowell}, Gavin and {Rudnick}, Lawrence and {Sano}, Hidetoshi and {Sasaki}, Manami and {Roberto}, Soria and {Uro{\v{s}}evi{\'c}}, Dejan and {Vukoti{\'c}}, Branislav and {West}, Jennifer},
        title = "{Teleios (G305.4{\textendash}2.2) {\textendash} the mystery of a perfectly shaped new galactic supernova remnant}",
      journal = {\pasa},
         year = 2025,
        month = aug,
       volume = {42},
          eid = {e104},
        pages = {e104},
          doi = {10.1017/pasa.2025.10045},
archivePrefix = {arXiv},
       eprint = {2505.04041},
 primaryClass = {astro-ph.HE},
       adsurl = {https://ui.adsabs.harvard.edu/abs/2025PASA...42..104F}
}

@ARTICLE{XMM_cat,
       author = {{Webb}, N.~A. and {Coriat}, M. and {Traulsen}, I. and {Ballet}, J. and {Motch}, C. and {Carrera}, F.~J. and {Koliopanos}, F. and {Authier}, J. and {de la Calle}, I. and {Ceballos}, M.~T. and {Colomo}, E. and {Chuard}, D. and {Freyberg}, M. and {Garcia}, T. and {Kolehmainen}, M. and {Lamer}, G. and {Lin}, D. and {Maggi}, P. and {Michel}, L. and {Page}, C.~G. and {Page}, M.~J. and {Perea-Calderon}, J.~V. and {Pineau}, F.-X. and {Rodriguez}, P. and {Rosen}, S.~R. and {Santos Lleo}, M. and {Saxton}, R.~D. and {Schwope}, A. and {Tom{\'a}s}, L. and {Watson}, M.~G. and {Zakardjian}, A.},
        title = "{The XMM-Newton serendipitous survey. IX. The fourth XMM-Newton serendipitous source catalogue}",
      journal = {\aap},
         year = 2020,
        month = sep,
       volume = {641},
          eid = {A136},
        pages = {A136},
          doi = {10.1051/0004-6361/201937353},
archivePrefix = {arXiv},
       eprint = {2007.02899},
 primaryClass = {astro-ph.HE},
       adsurl = {https://ui.adsabs.harvard.edu/abs/2020A&A...641A.136W}
}

@ARTICLE{Pennock2022,
       author = {{Pennock}, Clara M. and {van Loon}, Jacco Th and {Anih}, Joy O. and {Maitra}, Chandreyee and {Haberl}, Frank and {Sansom}, Anne E. and {Ivanov}, Valentin D. and {Cowley}, Michael J. and {Afonso}, Jos{\'e} and {Ant{\'o}n}, Sonia and {Cioni}, Maria-Rosa L. and {Craig}, Jessica E.~M. and {Filipovi{\'c}}, Miroslav D. and {Hopkins}, Andrew M. and {Nanni}, Ambra and {Prandoni}, Isabella and {Vardoulaki}, Eleni},
        title = "{The VMC survey - XLIX. Discovery of a population of quasars dominated by nuclear dust emission behind the Magellanic Clouds}",
      journal = {\mnras},
         year = 2022,
        month = oct,
       volume = {515},
       number = {4},
        pages = {6046-6065},
          doi = {10.1093/mnras/stac2096},
archivePrefix = {arXiv},
       eprint = {2207.12301},
 primaryClass = {astro-ph.GA},
       adsurl = {https://ui.adsabs.harvard.edu/abs/2022MNRAS.515.6046P}
}

@ARTICLE{Becker2006,
       author = {{Becker}, W. and {Hui}, C.~Y. and {Aschenbach}, B. and {Iyudin}, A.},
        title = "{Exploring the Central Compact Object in the RX J0852.0-4622 Supernova Remnant with XMM-Newton}",
      journal = {arXiv e-prints},
         year = 2006,
        month = jul,
          eid = {astro-ph/0607081},
        pages = {astro-ph/0607081},
          doi = {10.48550/arXiv.astro-ph/0607081},
archivePrefix = {arXiv},
       eprint = {astro-ph/0607081},
 primaryClass = {astro-ph},
       adsurl = {https://ui.adsabs.harvard.edu/abs/2006astro.ph..7081B}
}

@ARTICLE{Ho2026,
       author = {{Ho}, Wynn C.~G. and {Simkhayeva}, Esther and {Potekhin}, Alexander Y.},
        title = "{Neutron star cooling implications and magnetic field of the Vela Junior central compact object from all XMM─Newton and Chandra spectra}",
      journal = {\mnras},
         year = 2026,
        month = mar,
       volume = {546},
       number = {3},
          eid = {stag126},
        pages = {stag126},
          doi = {10.1093/mnras/stag126},
archivePrefix = {arXiv},
       eprint = {2601.14388},
 primaryClass = {astro-ph.HE},
       adsurl = {https://ui.adsabs.harvard.edu/abs/2026MNRAS.546ag126H}
}

@ARTICLE{Suherli2026,
       author = {{Suherli}, Janette and {Seitenzahl}, Ivo R. and {Safi-Harb}, Samar and {Vogt}, Fr{\'e}d{\'e}ric P.~A. and {Ho}, Wynn C.~G. and {Ghavamian}, Parviz and {Li}, Chuan-Jui and {Ruiter}, Ashley J. and {Crocker}, Roland M. and {Roy}, Arpita and {Sutherland}, Ralph},
        title = "{Intertwined Birth and Death: A Herbig─Haro Outflow Resolves the Distance to Vela Junior}",
      journal = {\apjl},
         year = 2026,
        month = feb,
       volume = {997},
       number = {2},
          eid = {L36},
        pages = {L36},
          doi = {10.3847/2041-8213/ae27c4},
archivePrefix = {arXiv},
       eprint = {2512.04956},
 primaryClass = {astro-ph.HE},
       adsurl = {https://ui.adsabs.harvard.edu/abs/2026ApJ...997L..36S}
}

@ARTICLE{2015Allen,
       author = {{Allen}, G.~E. and {Chow}, K. and {DeLaney}, T. and {Filipovi{\'c}}, M.~D. and {Houck}, J.~C. and {Pannuti}, T.~G. and {Stage}, M.~D.},
        title = "{On the Expansion Rate, Age, and Distance of the Supernova Remnant G266.2-1.2 (Vela Jr.)}",
      journal = {\apj},
         year = 2015,
        month = jan,
       volume = {798},
       number = {2},
          eid = {82},
        pages = {82},
          doi = {10.1088/0004-637X/798/2/82},
archivePrefix = {arXiv},
       eprint = {1410.7435},
 primaryClass = {astro-ph.HE},
       adsurl = {https://ui.adsabs.harvard.edu/abs/2015ApJ...798...82A}
}

@ARTICLE{BradleyWR16,
       author = {{Bradley}, Aaron and {Filipovi{\'c}}, Miroslav D. and {Smeaton}, Zachary and {Hidetoshi}, Sano and {Fukui}, Yasuo and {Bordiu}, Cristobal and {Cichowolski}, Silvina and {Tothill}, Nick F.~H. and {Alsaberi}, Rami Z.~E. and {Bufano}, Filomena and {Dai}, Shi and {Gordon}, Yjan A. and {Hopkins}, Andrew and {Jarrett}, Thomas H. and {Koribalski}, B{\"a}rbel S. and {Lazarevi{\'c}}, Sanja and {Riseley}, Chris J. and {Rowell}, Gavin and {Sasaki}, Manami and {Uro{\v{s}}evi{\'c}}, Dejan and {Vernstrom}, Tessa},
        title = "{Evolutionary map of the Universe: Detection and analysis of the shell surrounding the runaway Wolf-Rayet star WR16}",
      journal = {\pasa},
         year = 2025,
        month = jul,
       volume = {42},
          eid = {e101},
        pages = {e101},
          doi = {10.1017/pasa.2025.10070},
archivePrefix = {arXiv},
       eprint = {2506.23588},
 primaryClass = {astro-ph.SR},
       adsurl = {https://ui.adsabs.harvard.edu/abs/2025PASA...42..101B}
}

@ARTICLE{BradleyWR40,
       author = {{Bradley}, A.~C. and {Smeaton}, Z.~J. and {Filipovi{\'c}}, M.~D. and {Tothill}, N.~F.~H. and {Alsaberi}, R.~Z.~E. and {Collier}, J.~D. and {Gordon}, Y.~A. and {Hopkins}, A.~M. and {Zakir}, H.},
        title = "{Evolutionary Map of the Universe: Detection of the Wolf-Rayet Star WR40}",
      journal = {Serbian Astronomical Journal},
         year = 2025,
        month = nov,
       volume = {211},
        pages = {65-70},
          doi = {10.2298/SAJ250529001B},
archivePrefix = {arXiv},
       eprint = {2510.02615},
 primaryClass = {astro-ph.SR},
       adsurl = {https://ui.adsabs.harvard.edu/abs/2025SerAJ.211...65B}
}

@ARTICLE{BuemiHRCar,
       author = {{Buemi}, C.~S. and {Trigilio}, C. and {Leto}, P. and {Umana}, G. and {Ingallinera}, A. and {Cavallaro}, F. and {Cerrigone}, L. and {Agliozzo}, C. and {Bufano}, F. and {Riggi}, S. and {Molinari}, S. and {Schillir{\`o}}, F.},
        title = "{Exploring the multifaceted circumstellar environment of the luminous blue variable HR Carinae}",
      journal = {\mnras},
         year = 2017,
        month = mar,
       volume = {465},
       number = {4},
        pages = {4147-4158},
          doi = {10.1093/mnras/stw3074},
archivePrefix = {arXiv},
       eprint = {1612.05039},
 primaryClass = {astro-ph.SR},
       adsurl = {https://ui.adsabs.harvard.edu/abs/2017MNRAS.465.4147B}
}

@ARTICLE{Panagia_Felli1975,
       author = {{Panagia}, N. and {Felli}, M.},
        title = "{The spectrum of the free-free radiation from extended envelopes.}",
      journal = {\aap},
         year = 1975,
        month = feb,
       volume = {39},
        pages = {1-5},
       adsurl = {https://ui.adsabs.harvard.edu/abs/1975A&A....39....1P}
}

@ARTICLE{Crowther_07,
       author = {{Crowther}, Paul A.},
        title = "{Physical Properties of Wolf-Rayet Stars}",
      journal = {\araa},
         year = 2007,
        month = sep,
       volume = {45},
       number = {1},
        pages = {177-219},
          doi = {10.1146/annurev.astro.45.051806.110615},
archivePrefix = {arXiv},
       eprint = {astro-ph/0610356},
 primaryClass = {astro-ph},
       adsurl = {https://ui.adsabs.harvard.edu/abs/2007ARA&A..45..177C}
}

@ARTICLE{Ibrahim,
       author = {{Ibrahim}, A.~Y. and {Borghese}, A. and {Rea}, N. and {Coti Zelati}, F. and {Parent}, E. and {Russell}, T.~D. and {Ascenzi}, S. and {Sathyaprakash}, R. and {G{\"o}tz}, D. and {Mereghetti}, S. and {Topinka}, M. and {Rigoselli}, M. and {Savchenko}, V. and {Campana}, S. and {Israel}, G.~L. and {Tiengo}, A. and {Perna}, R. and {Turolla}, R. and {Zane}, S. and {Esposito}, P. and {Rodr{\'\i}guez Castillo}, G.~A. and {Graber}, V. and {Possenti}, A. and {Dehman}, C. and {Ronchi}, M. and {Loru}, S.},
        title = "{Deep X-Ray and Radio Observations of the First Outburst of the Young Magnetar Swift J1818.0-1607}",
      journal = {\apj},
         year = 2023,
        month = jan,
       volume = {943},
       number = {1},
          eid = {20},
        pages = {20},
          doi = {10.3847/1538-4357/aca528},
archivePrefix = {arXiv},
       eprint = {2211.12391},
 primaryClass = {astro-ph.HE},
       adsurl = {https://ui.adsabs.harvard.edu/abs/2023ApJ...943...20I}
}

@BOOK{Vink_SNR,
       author = {{Vink}, Jacco},
        title = "{Physics and Evolution of Supernova Remnants}",
         year = 2020,
          doi = {10.1007/978-3-030-55231-2},
       adsurl = {https://ui.adsabs.harvard.edu/abs/2020pesr.book.....V}
}

@ARTICLE{Mao,
       author = {{Mao}, Minnie Y. and {Huynh}, Minh T. and {Norris}, Ray P. and {Dickinson}, Mark and {Frayer}, Dave and {Helou}, George and {Monkiewicz}, Jacqueline A.},
        title = "{No Evidence for Evolution in the Far-infrared-Radio Correlation out to z \raisebox{-0.5ex}\textasciitilde 2 in the Extended Chandra Deep Field South}",
      journal = {\apj},
         year = 2011,
        month = apr,
       volume = {731},
       number = {2},
          eid = {79},
        pages = {79},
          doi = {10.1088/0004-637X/731/2/79},
archivePrefix = {arXiv},
       eprint = {1102.3249},
 primaryClass = {astro-ph.CO},
       adsurl = {https://ui.adsabs.harvard.edu/abs/2011ApJ...731...79M}
}

@ARTICLE{bell,
       author = {{Bell}, Eric F.},
        title = "{Estimating Star Formation Rates from Infrared and Radio Luminosities: The Origin of the Radio-Infrared Correlation}",
      journal = {\apj},
         year = 2003,
        month = apr,
       volume = {586},
       number = {2},
        pages = {794-813},
          doi = {10.1086/367829},
archivePrefix = {arXiv},
       eprint = {astro-ph/0212121},
 primaryClass = {astro-ph},
       adsurl = {https://ui.adsabs.harvard.edu/abs/2003ApJ...586..794B}
}

@ARTICLE{ULIRG,
       author = {{Lutz}, D. and {Spoon}, H.~W.~W. and {Rigopoulou}, D. and {Moorwood}, A.~F.~M. and {Genzel}, R.},
        title = "{The Nature and Evolution of Ultraluminous Infrared Galaxies:A Mid-Infrared Spectroscopic Survey}",
      journal = {\apjl},
         year = 1998,
        month = oct,
       volume = {505},
       number = {2},
        pages = {L103-L107},
          doi = {10.1086/311614},
archivePrefix = {arXiv},
       eprint = {astro-ph/9806270},
 primaryClass = {astro-ph},
       adsurl = {https://ui.adsabs.harvard.edu/abs/1998ApJ...505L.103L}
}

@ARTICLE{Ocran,
       author = {{Ocran}, E.~F. and {Taylor}, A.~R. and {Stil}, J.~M. and {Vaccari}, M. and {Sekhar}, S. and {Ishwara-Chandra}, C.~H. and {Kim}, Jae-Woo},
        title = "{Radio continuum spectra of SFGs in the XMM-LSS Field below threshold}",
      journal = {\mnras},
         year = 2025,
        month = jun,
       volume = {540},
       number = {1},
        pages = {984-1005},
          doi = {10.1093/mnras/staf758},
archivePrefix = {arXiv},
       eprint = {2505.13267},
 primaryClass = {astro-ph.GA},
       adsurl = {https://ui.adsabs.harvard.edu/abs/2025MNRAS.540..984O}
}

@ARTICLE{Filipovic_ORC,
       author = {{Filipovi{\'c}}, Miroslav D. and {Smeaton}, Zachary and {Bradley}, Aaron and {Kothes}, Roland and {Crawford}, Evan J. and {Ahmad}, Adeel and {Akahori}, Takuya and {Barnes}, Luke and {Bordiu}, Cristobal and {Dai}, Shi and {Duchesne}, Stefan William and {Gordon}, Yjan and {Gupta}, Nikhel and {Hopkins}, Andrew and {Koribalski}, B{\"a}rbel Silvia and {Lazarevi{\'c}}, Sanja and {Leahy}, Denis and {Luken}, Kieran and {Macgregor}, Peter and {Mailvaganam}, Anilkumar and {Mehmood}, Saad and {Norris}, Ray and {Novaretti}, Nastasia and {Park}, Laurence and {Riggi}, Simone and {Riseley}, Christopher and {Rowell}, Gavin and {Sasaki}, Manami and {Shabala}, Stanislav and {Taziaux}, Sam and {Tothill}, Nicholas and {Uro{\v{s}}evi{\'c}}, Dejan and {Velovi{\'c}}, Velibor and {Vernstrom}, Tessa and {West}, Jennifer and {Zafar}, Tayyaba},
        title = "{ASKAP EMU detection of an Odd Radio Circle (ORC) candidate: J094412─751016 (Anglerfish)}",
      journal = {\pasa},
         year = 2026,
        month = apr,
       volume = {43},
          eid = {e043},
        pages = {e043},
          doi = {10.1017/pasa.2026.10186},
archivePrefix = {arXiv},
       eprint = {2603.21467},
 primaryClass = {astro-ph.GA},
       adsurl = {https://ui.adsabs.harvard.edu/abs/2026PASA...43...43F}
}

@ARTICLE{HerschelCatalog,
       author = {{Marton}, G. and {Gezer}, I. and {Madar{\'a}sz}, M. and {Dionatos}, O. and {Audard}, M. and {Roquette}, J. and {Hernandez}, D. and {Paladini}, R. and {Altieri}, B.},
        title = "{The new Herschel/PACS Point Source Catalogue}",
      journal = {\aap},
         year = 2024,
        month = aug,
       volume = {688},
          eid = {A203},
        pages = {A203},
          doi = {10.1051/0004-6361/202450032},
archivePrefix = {arXiv},
       eprint = {2406.03116},
 primaryClass = {astro-ph.IM},
       adsurl = {https://ui.adsabs.harvard.edu/abs/2024A&A...688A.203M}
}

@BOOK{Draine_ISM,
       author = {{Draine}, Bruce T.},
        title = "{Physics of the Interstellar and Intergalactic Medium}",
         year = 2011,
       adsurl = {https://ui.adsabs.harvard.edu/abs/2011piim.book.....D}
}

\end{document}